\documentclass[
    reprint,
    amsmath,
    amssymb,
    aps,
    prd,
    floatfix
]{revtex4-2}

\usepackage{graphicx}
\usepackage{booktabs}
\usepackage{mathtools}
\usepackage{csquotes}
\usepackage[hidelinks]{hyperref}

\usepackage{comment}
\usepackage{orcidlink}
\usepackage{placeins} 
\usepackage{lineno}
\newcommand{\Ethr}{E^{(2)}_{\rm thr}}
\usepackage{float}
\usepackage{dcolumn}
\usepackage{bm, amsmath}
\usepackage[dvipsnames, x11names]{xcolor}
\begin{document}

\title{Separating mean-field and correlated spectral-function contributions with realistic correlated nucleon kinematics in the \textsc{NuWro} and NEUT event generators}

\author{Rwik Dharmapal Banerjee\,\orcidlink{0000-0003-3639-7532}\,}\email{rwikdharmapal.banerjee@phd.uwr.edu.pl}
\affiliation{Institute of Theoretical Physics, University of Wroc{\l}aw,
plac Maxa Borna 9, 50-204 Wroc{\l}aw, Poland}

\author{J.~McKean\,\orcidlink{0009-0005-6100-6195}\,}\email{mckean.jake.42u@st.kyoto-u.ac.jp}
\affiliation{Kyoto University, Department of Physics, Kyoto, Japan}

\date{\today}
\begin{abstract}
We present spectral functions (SFs) of $^{12}$C, $^{16}$O, and $^{40}$Ar in which the
mean-field (MF) and correlated (CORR) contributions are calculated and stored separately. We
implement these SFs in the \textsc{NuWro} and \textsc{NEUT} Monte Carlo event generators.
The MF component is obtained from relativistic mean-field calculations and resolved shell
by shell. The CORR component follows the convolution model, allowing the CORR partner nucleon to be sampled conditionally on the struck nucleon's momentum and removal energy, rather than imposing strict back-to-back kinematics.
The SFs are benchmarked against inclusive $(e,e')$ scattering data, providing a description comparable to that of previously available SFs.
We then compare against exclusive CC$1\mu2p0\pi$ measurements from MicroBooNE and a monoenergetic missing-energy measurement from JSNS$^{2}$. 
In MicroBooNE, realistic partner sampling increases the selected cross section by 7\% in \textsc{NuWro} and 2\% in \textsc{NEUT}, although these effects are smaller than the differences between the generators.
In contrast, the JSNS$^{2}$ comparison reveals consistent effects of the partner treatment in both generators, particularly around the two-nucleon threshold.
These results demonstrate that the impact of realistic SRC modeling is observable-dependent and highlight the potential of missing-energy measurements to constrain them. The framework presented here provides a flexible basis for improving nuclear structure and correlated-nucleon kinematics in neutrino event generators, as required by the precision of next-generation experiments.
\end{abstract}
\maketitle

\section{Introduction}

Precise modeling of neutrino--nucleus interactions is a prerequisite for accelerator-based
neutrino-oscillation experiments, such as T2K~\cite{T2K:2011qtm}, NOvA~\cite{NOvA:2004blv}, SBN~\cite{MicroBooNE:2015bmn}, Hyper-Kamiokande~\cite{Hyper-Kamiokande:2018ofw}, and
DUNE~\cite{DUNE:2020ypp}. In the energy range relevant to these experiments, a large fraction of the events originate from
quasielastic (QE) scattering, and the description of the nuclear ground state affects
the distribution of the energy and momentum transferred to the nucleus and thereby the
reconstructed neutrino energy. Since the uncertainties of the interaction models are expected to dominate the systematic error budget of the next generation of experiments \cite{Abe_2023, thet2kcollaboration2026updatedt2kmeasurementneutrino}, event generators, such as \textsc{NuWro}~\cite{Juszczak:2005zs}, \textsc{NEUT}~\cite{NEUT:Hayato2021},
\textsc{GENIE}~\cite{Andreopoulos:2009rq}, \textsc{GiBUU}~\cite{GiBUU:BUSS20121}, and \textsc{Achilles}~\cite{Achilles:PhysRevD.107.033007}, are increasingly required to implement models with a more realistic description of the underlying nuclear dynamics.

For a long time, Monte Carlo (MC) event generators described the nuclear ground state with the Fermi
gas models~\cite{Smith:1972xh,PhysRevC.70.055503}. In these
models, nucleons occupy momentum states up to a (local) Fermi momentum and are bound by an average
binding energy. They have no shell structure and no high-momentum tail. Generators are currently increasingly adopting realistic SFs~\cite{SF:BENHAR1994493,PhysRevD.108.113009}, which give the joint distribution of
the momentum and removal energy of a bound nucleon. SFs are generally derived from nuclear many-body theory
and constrained by $(e,e'p)$ data~\cite{e4nu:Ankowski_2023,PhysRevD.105.112002}. Within this single framework, both the shell structure of the nucleus and the correlations between nucleons are described.

Electron-scattering experiments have long established that short-range correlations (SRCs) between nucleons
are a sizable and universal feature of nuclear structure, see Refs.~\cite{CLAS:2005ola, Duer2018,PhysRevLett.108.092502,MOUGEY1976461,LAPIKAS1993297,KRAMER2001267}. The short-range dynamics of the nucleon--nucleon
interaction gives rise to CORR pairs characterized
by large relative momenta and comparatively small
center-of-mass (CM) momenta, see Refs.~\cite{FRANKFURT1981215,CiofidegliAtti:2015lcu,Schiavilla:2006xx,PhysRevC.89.024305}. Inclusive and two-nucleon knockout measurements show that about 20\% of the nucleons in medium-mass and heavy nuclei belong to SRC pairs. These pairs account for nearly all nucleons with momenta above the Fermi
momentum~\cite{Hen:2016kwk}. In the SF approach, they
form a CORR component at large momenta and removal energies~\cite{Rohe:2004dz}. Recent inclusive electron-scattering measurements have further investigated the nuclear
dependence of SRC contributions through cross-section
ratios in kinematic regions dominated by two-nucleon
correlations~\cite{ZHANG2026140087}. 

A visible imprint of back-to-back proton configurations in
charged-current interactions on argon was observed by ArgoNeuT~\cite{ArgoNeuT:2014ihi}, although a later \textsc{NuWro} analysis concluded that the origin of those configurations might not be related to SRC pairs~\cite{PhysRevC.93.035502}. Reference~\cite{PhysRevC.94.045501} agrees with this and concludes that these events may arise from resonance production on the struck nucleon, followed by pion emission and absorption on a CORR pair. 

Scattering from the CORR component leads to the emission of a second nucleon at the primary vertex. This gives rise to multinucleon final states even when the probe interacts through a one-body current. When the CORR partner escapes detection, its undetected energy can bias calorimetric estimates of the neutrino energy. With the ND280 upgrade of T2K~\cite{T2K:2019bbb} and with liquid-argon time projection chambers~\cite{MicroBooNE:2016pwy},
which can detect protons at lower momenta, experimental measurements are becoming increasingly  sensitive to these effects. Describing these effects calls for a model of SRCs that treats different target nuclei consistently and realistically. 

 So far, MC generators have generally described SRCs only schematically: their SF tables do not separate
the MF and CORR contributions, and an event is assigned an SRC partner on the basis of semi-empirical phase-space criteria. The kinematics of the SRC nucleon are subsequently modeled independently of the nuclear model used to construct the SF. In particular, the \textsc{NuWro} and \textsc{NEUT} generators have mostly used a back-to-back approach to model the SRC kinematics, neglecting the CM momentum of the SRC pair, and tying the energy of the partner to the momentum of the struck nucleon rather than to its
removal energy, so that energy is conserved only on average. 

Although such approximations do not directly affect the inclusive cross section, they limit the ability of the generators to describe exclusive observables and the energy balance of the event,
on which calorimetric reconstruction of the neutrino energy relies. This is particularly important for two-nucleon knockout measurements, where contributions from scattering with SRC pairs must be distinguished from those arising from two-body currents, such as meson-exchange currents (MEC), and final-state interactions (FSI), since all three populate the same final states with
different kinematics. The identification of observables
capable of disentangling these contributions remains
an active subject of investigation. 
Reference~\cite{Bueno:2026cqo} recently proposed the ratio of
neutral-current to charged-current two-proton
production as a function of the relative momentum
of the outgoing proton pair to constrain SRC
contributions in neutrino--argon scattering.

The relation between SRC and the structure of the SF at large
momenta and removal energies was investigated in Ref.~\cite{CiofidegliAtti:1995qe}, and a step towards implementing a consistent description was first made in an MC generator, \textsc{NuWro}, in Ref.~\cite{Ankowski:2025umq}, where a dedicated CORR SF was constructed for \(^{40}\)Ar, allowing the kinematics of the CORR partner to be generated consistently with the underlying nuclear model. Earlier constructions of SFs for medium-mass nuclei, see Refs.~\cite{PhysRevC.77.044311,PhysRevC.74.054316}, also attempted to account for the finite CM motion of CORR pairs, employing the approach of Ref.~\cite{Kulagin:2004ie}. Microscopic calculations have investigated
the effects of SRCs on single- and two-nucleon
emission in lepton--nucleus
scattering~\cite{PhysRevC.94.024611}.

In this work, we extend the approach of Ref.~\cite{Ankowski:2025umq} by constructing the CORR SFs of \(^{12}\)C, \(^{16}\)O, and \(^{40}\)Ar within the model of Ref.~\cite{CiofidegliAtti:1995qe}, so that $^{12}$C and $^{16}$O, the targets of T2K and
Hyper-Kamiokande, and $^{40}$Ar, the target of SBN and DUNE, are described within a single
framework. Instead of selecting SRC events a posteriori by
semi-empirical phase-space criteria, we construct SFs in which the MF and CORR parts are kept
separate. The MF part is obtained from relativistic mean field (RMF) calculations and is stored separately shell by shell. This provides a flexible description of the MF component, allowing future refinements of the underlying nuclear model and the introduction of nuclear-structure uncertainties. The CORR part is constructed from the model of Ref.~\cite{CiofidegliAtti:1995qe}, so that SRC events follow directly from the nuclear model. Instead of a back-to-back partner, the partner nucleon is generated from the same model
as the struck nucleon, conserving energy in every event and carrying the CM motion of the pair. The SFs and the MC algorithm for the CORR partner are implemented in both \textsc{NuWro} and \textsc{NEUT}; to our knowledge, this is the first nuclear
model developed simultaneously in two neutrino event generators.

The paper is organized as follows. Section~\ref{sec:sf_intro} introduces the SF formalism. Section~\ref{sec:mf-component} and \ref{sec:corr_comp} introduce the MF and CORR SF components respectively while their construction and properties are introduced in Sec.~\ref{sec:sf-construction}. Then, Sec.~\ref{sec:sf-gen-implementation} shows the implementation in the \textsc{NEUT} and \textsc{NuWro} neutrino event generators, the MC algorithm for the partner, the comparison with
other SFs, and the cross-validation of the two implementations. In Sec.~\ref{sec:data-comps}, the predictions are compared with experimental measurements. Finally, Sec.~\ref{sec:conclusion} summarizes our conclusions.

\section{Spectral Function}
\label{sec:sf_intro}
\subsection{Definition}

The SF provides a description of the nuclear ground state in terms of the joint distribution of the momentum and removal energy of bound nucleons. Within the impulse approximation (IA), the interaction is assumed to take place with a single nucleon carrying initial momentum $\mathbf{p}$, while the remaining $A-1$ nucleons form the residual system. The probability of removing a nucleon with initial momentum $\mathbf{p}$ and leaving the residual system with the corresponding removal energy $E=M^\ast_{A-1}+M-M_A$, where $M_A$ is the mass of the target nucleus, $M^\ast_{A-1}$ the mass of the residual system including its excitation energy, and $M$ the nucleon mass, is described by the SF, $P(\textbf{p},E)$, which is defined separately for protons and neutrons.

\subsection{Decomposition}
The nuclear SF contains contributions associated with different components of the nuclear ground state. It can be decomposed into a MF contribution, describing nucleons occupying shell-model states, and a CORR contribution arising predominantly from SRC,
\begin{equation}
P(\mathbf{p},E)
=
P_{\mathrm{MF}}(\mathbf{p},E)
+
P_{\mathrm{CORR}}(\mathbf{p},E).
\end{equation}

Throughout this work, the SF of each nucleon species, $\tau=p,n$, is normalized to unity,
\begin{equation}
\int d^3p\,dE\;P^{\tau}(\mathbf{p},E)=1 ,
\label{eq:norm}
\end{equation}
so that the MF and CORR strengths,
\begin{equation}
S^{\tau}_{\rm MF}=\int d^3p\,dE\,P^{\tau}_{\rm MF}(\mathbf{p},E)
\end{equation}

and

\begin{equation}
S^{\tau}_{\rm CORR}=\int d^3p\,dE\,P^{\tau}_{\rm CORR}(\mathbf{p},E),
\end{equation}

satisfy

\begin{equation}
S^{\tau}_{\rm MF}+S^{\tau}_{\rm CORR}=1.
\end{equation}

To simplify the notation, the label $\tau$ is
suppressed below. The two components populate different regions of momentum and removal energy and, importantly for MC event generator applications, correspond to different descriptions of the hadronic final state. In the MF contribution, the interaction involves only the struck nucleon at the primary interaction vertex, whereas for the CORR contribution an additional CORR partner nucleon is associated with the interaction.

\section{Mean-field component}
\label{sec:mf-component}
\subsection{Generalities}
\label{sec:MF-component}
The MF contribution describes nucleons occupying single-particle shell-model states. In this picture, removal of the struck nucleon leaves the residual $(A-1)$ system with a hole in a particular shell $\alpha$. The MF part of the spectral function can be written as a sum over the occupied single-particle states,
\begin{equation}
P_{\mathrm{MF}}(\mathbf{p},E)
=
\sum_{\alpha}
S_{\alpha}\,
n_{\alpha}(\mathbf{p})\,
F_{\alpha}(E-E_{\alpha}),
\label{eq:pmf}
\end{equation}
where $n_{\alpha}(\mathbf{p})$ is the momentum distribution of a nucleon in the shell $\alpha$, $E_{\alpha}$ denotes the corresponding removal energy, and $S_{\alpha}$ is its spectroscopic strength. The function $F_{\alpha}$ describes the distribution of the removal strength around $E_{\alpha}$ and accounts for the finite width of the shell. The normalization of the individual momentum and energy distributions is chosen such that
\begin{equation}
\int d^3p\, n_{\alpha}(\mathbf{p}) = 1,
\quad
\int dE\, F_{\alpha}(E-E_{\alpha}) = 1,
\end{equation}
so that the integrated contribution of a given shell is determined by $S_{\alpha}$. Consequently,
\begin{equation}
\int d^3p\,dE\,
P_{\mathrm{MF}}(\mathbf{p},E)
=
\sum_{\alpha}S_{\alpha}.
\end{equation}

We write the spectroscopic strength as
\begin{equation}
S_\alpha=\frac{\mathcal{N}_\alpha}{N_\tau}\,Z_\alpha ,
\label{eq:Salpha}
\end{equation}

where $\mathcal{N}_\alpha$ is the number of nucleons of species $\tau$ occupying the shell
$\alpha$ in the independent-particle picture ($\mathcal{N}_\alpha=2j_\alpha+1$ for a filled
shell), $N_\tau=Z$ or $N$, and $Z_\alpha\le1$ is the spectroscopic factor, which accounts
for the depletion of the shell by nucleon--nucleon correlations. The normalization~\eqref{eq:norm} then requires $\sum_\alpha S_\alpha=1-S_{\rm CORR}$; the values of $Z_\alpha$ are given in
Ref.~\cite{McKean:25}.

\label{sec:rmf_sf}
\subsection{RMF bound-state wavefunctions}
The MF component of the SF is constructed using relativistic single-particle wavefunctions obtained within the RMF framework. Calculations are performed for  $^{12}$C, $^{16}$O and
$^{40}$Ar.

Within the RMF framework, nucleons are described by Dirac spinors interacting through self-consistent scalar and vector mean fields. The interactions with the mean fields are mediated by the $\sigma$,
$\omega$ and $\rho$ meson fields, with an additional Coulomb field for protons. The bound-state wavefunctions are obtained using numerical routines described in~\cite{PhysRevC.64.024614, PhysRevC.101.015503}, which extend the \texttt{TIMORA} framework~\cite{Walecka:97, computational-nuclear-physics-book} and include non-linear sigma meson couplings and the rho-exchange of the NLSH model~\cite{NLSH}. 

The bound nucleon states are the stationary-state solutions to the Dirac equation  
\begin{equation}
\label{eq:RMF-dirac-eq-matrix}
\Big[ -i \boldsymbol{\mathbf{\alpha}}\cdot\boldsymbol{\mathbf{\nabla}} + g_{V} V^{0}(r) + \beta\big(M - g_{S}S(r)\big) \Big]\Psi(\mathbf{r}) = E \hspace{2pt} \Psi(\mathbf{r}),
\end{equation}
where $M$ is the mass of the nucleon and $V^{0}(r)$ and $S(r)$ are the vector and scalar potentials respectively. Each potential is given as a function of radial distance, $r$, and has a respective coupling term, $g$. 

Assuming that the nuclei are spherically symmetric (for $^{40}$Ar, this is not strictly true). The bound state solution, $\Psi(\mathbf{r})$, can be expanded as
\begin{equation}
\Psi(\mathbf{r}) = \sum_{q} A_{q}\mathcal{U}_{q},
\end{equation}
\noindent where $q$ is the set of quantum numbers corresponding to the state. It can be explicitly expressed as $q = \{n, l, j, m, t\}$. $\mathcal{U}_{q}$ are the positive energy solutions and $A_{q}$ are the baryon creation operators. We then apply the following ansatz for $\mathcal{U}_{q}$. 
\begin{equation}\label{eq:rmf-bound-wavefunction}
\mathcal{U}_{q}(\mathbf{r}) = \begin{pmatrix}i \frac{G_{n \kappa t}(r)}{r}\Phi_{\kappa m} \\ - \frac{F_{n\kappa t}(r)}{r}\Phi_{-\kappa m} \end{pmatrix}\zeta_{t}.
\end{equation}
Here $\kappa$ identifies the nuclear orbital of the state, also referred to as the nuclear shell. The functions, $G(r)$ and $F(r)$ correspond to the upper and lower radial components of the Dirac spinor. $\Phi_{\kappa m}$ are spinor spherical harmonics and encode the angular dependence. $\zeta$ is the isospin projection operator where $t = 1/2$ is for protons and $t=-1/2$ is for neutrons. 

The relativistic angular momentum quantum number, $\kappa$, is defined by
\begin{equation}
\begin{cases}
\kappa = -l-1 & \text{for }  j = l + 1/2\\
\kappa = l    & \text{for }  j = l - 1/2
\end{cases}
\end{equation}

The single-particle wavefunctions are then normalized such that
\begin{equation}
\int_0^\infty dr~(|G_{\alpha}(r)|^2+|F_{\alpha}(r)|^2)=1
\label{eq:rmf_wavefunction_norm}
\end{equation}
where $\alpha$ represents the nuclear shell. 

\section{Correlated component}
\label{sec:corr_comp}

The CORR contribution to the SF describes nucleons participating in SRCs. In this work, we build the CORR SFs as in the model of Ref.~\cite{CiofidegliAtti:1995qe}. The short-range dynamics of the CORR nucleon pair is assumed to be largely decoupled from the remaining $(A-2)$ nucleons, which are left in their ground state, so that the removal energy cannot be lower than the two-nucleon threshold $E^{(2)}_{\rm thr}$.

\subsection{Definition}

Following the model of Ref.~\cite{CiofidegliAtti:1995qe}, for a struck nucleon with initial momentum $\mathbf{p}$ and its CORR partner with momentum $\mathbf{h}$, the CORR contribution to the SF is written as

\begin{equation}
\begin{split}
P_{\mathrm{CORR}}(\mathbf{p},E)
&=
\int d^3h\,
\delta\left(E-E^{(2)}_{\mathrm{thr}}-T_{A-1}\right) \\
&\quad\times
n_{\mathrm{cm}}\left(|\mathbf{p}+\mathbf{h}|\right)
n_{\mathrm{rel}}\left(\left|\frac{\mathbf{p}-\mathbf{h}}{2}\right|\right).
\end{split}
\label{eq:pcorr}
\end{equation}

where $E^{(2)}_{\mathrm{thr}}$ is the two-nucleon (2N) knockout threshold energy and $T_{A-1}$ is the kinetic energy associated with the relative motion of the CORR nucleon and the residual $(A-2)$ system,
\begin{equation}
T_{A-1}
=
\frac{1}{2\mathcal{\mu}}
\left(
\frac{\mathbf{p}}{A-1}+\mathbf{h}
\right)^2,
\label{eq:TA1}
\end{equation}
where
\begin{equation}
\mathcal{\mu}
=
M\frac{A-2}{A-1},
\end{equation}
and $M$ is the nucleon mass. The functions $n_{\mathrm{cm}}$ and $n_{\mathrm{rel}}$ describe, respectively, the CM and relative momentum distributions of the CORR pair. In this work, we do not model \(nn\) and \(pp\) pairs because of their negligible presence~\cite{PhysRevC.102.064004}.

\begin{figure}[t]
\centering
\includegraphics[width=\columnwidth]{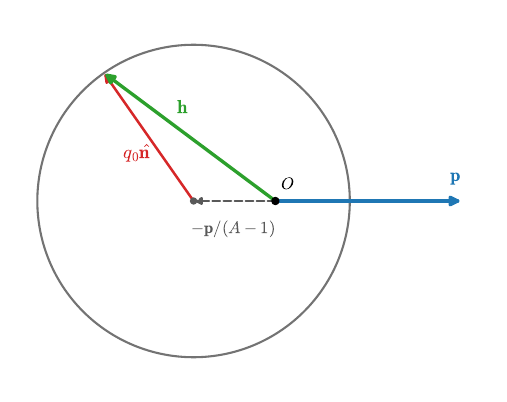}
\caption{Schematic of the kinematics of the CORR pair for a fixed momentum $\mathbf{p}$ and
removal energy $E$ of the struck nucleon. Energy conservation places the partner momentum
$\mathbf{h}$ on a sphere of radius $q_0=[2\mu(E-\Ethr)]^{1/2}$ centered at
$-\mathbf{p}/(A-1)$; $\hat{\mathbf{n}}$ is the direction of $\mathbf{q}=\mathbf{h}+\mathbf{p}/(A-1)$. The offset $p/(A-1)$ is strongly exaggerated for clarity.}
\label{fig:geometry}
\end{figure}

\subsection{Pair momentum distributions}

The CM momentum distribution is taken in the Gaussian form
\begin{equation}
n_{\mathrm{cm}}(K)
=
\left(\frac{\alpha_{\mathrm{cm}}}{\pi}\right)^{3/2}
\exp\left(-\alpha_{\mathrm{cm}}K^2\right),
\label{eq:ncm}
\end{equation}
where $\mathbf{K}=\mathbf{p}+\mathbf{h}$ is the CM momentum of the pair. The Gaussian form is supported by
exclusive $A(e,e'pp)$ measurements on carbon,
aluminium, iron and lead, which yield CM momentum
widths of approximately 140--170~MeV/$c$
\cite{PhysRevLett.121.092501}. The relative momentum distribution is parametrized as

\begin{equation}
n_{\mathrm{rel}}(k)
=
\frac{C_A}{4\pi}
\left[\sum_{i=1}^{2}
A_i\exp\left(-\alpha_i k^2\right)
\right],
\label{eq:nrel}
\end{equation}

with \(\mathbf{k} = \frac{\mathbf{p}-\mathbf{h}}{2}\) being the pair relative momentum.

\begin{figure*}[t]
    \centering
    \includegraphics[width=\textwidth]{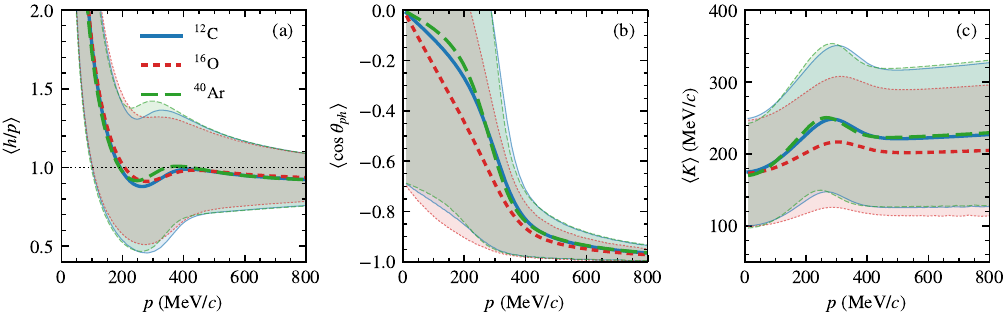}
    \caption{Comparison of the CORR-partner kinematics for $^{12}\mathrm{C}$, $^{16}\mathrm{O}$, and $^{40}\mathrm{Ar}$ as a function of the struck-nucleon momentum $p$. The panels show (a) the mean momentum ratio $\langle h/p\rangle$, (b) the mean opening-angle cosine $\langle \cos\theta_{ph}\rangle$, and (c) the mean CM momentum $\langle K\rangle$ of the CORR pair. The central curves denote the weighted mean values, while the shaded regions indicate the corresponding central $68\%$ intervals. The dotted line in (a) marks $h=p$.}  \label{fig:corr_partner_kinematics}
\end{figure*}

\subsection{Target-dependent parameters}

The parameters entering \(n_{\rm cm}\) and \(n_{\rm rel}\) are determined from the CORR momentum
distributions as parametrized in Ref.~\cite{CiofidegliAtti:1995qe}. For a given nucleus, the CORR part of the one-body momentum
distribution is expressed as
\begin{equation}
n_1(p)
=
\sum_{i=1}^{2} a_i \exp(-b_ip^2).
\label{eq:corr_onebody}
\end{equation}
 
The relation between \(n_1\) and \(n_{\rm rel}\) follows from
\begin{equation}
n_1(p)
=
4\pi
\int d^3K\,
n_{\mathrm{cm}}(K)
n_{\mathrm{rel}}
\left(
\left|\mathbf{p}-\frac{\mathbf{K}}{2}\right|
\right).
\label{eq:onebody_from_rel}
\end{equation}

\begin{table}[b]
\caption{Parameters used to construct the CORR SFs of the three nuclei considered in this work.}
\label{tab:corr_parameters}
\begin{ruledtabular}
\begin{tabular}{cccccccc}
Nucleus &
$C_A$ &
$\alpha_{\mathrm{cm}}$ &
$E_{\mathrm{thr}}^{(2)}$ &
$A_1$ &
$\alpha_1$ &
$A_2$ &
$\alpha_2$
\\
&
&
(fm$^2$) &
(MeV) &
(fm$^3$) &
(fm$^2$) &
(fm$^3$) &
(fm$^2$)
\\
\hline

$^{12}$C &
4.0 &
1.00 &
27.4 &
0.229 &
2.667 &
0.00645 &
0.23280
\\[4pt]

$^{16}$O &
4.2 &
1.20 &
23.0 &
0.130 &
1.976 &
0.00672 &
0.23057
\\[4pt]

$^{40}$Ar &
4.4 &
0.98 &
20.6 &
0.234 &
3.227 &
0.00699 &
0.23308
\\

\end{tabular}
\end{ruledtabular}
\end{table}

Since both $n_{\rm cm}$ and the two terms of $n_{\rm rel}$ are Gaussian, the convolution can be
evaluated analytically; the relations between the parameters of $n_1$ and $n_{\rm rel}$ and the calculations of the 2N-threshold are
discussed in Appendix~\ref{app:convolution}. The values of the parameters are collected in Table~\ref{tab:corr_parameters}.  Because the removal of a $pn$ pair leaves the same $(A-2)$ nucleus irrespective of which nucleon is
struck, the same threshold applies to the proton and neutron CORR SFs of a given nucleus. 

\subsection{Normalization}
\label{subsec:norm}

The model of Ref.~\cite{CiofidegliAtti:1995qe} fixes the CORR strength through $C_A$ as

\begin{equation}
S^{\rm ORIG}_{\rm CORR}=\int_0^\infty dp\,p^2\,n_1(p)
=\frac{C_A}{4\pi}\sum_{i=1}^{2}A_i\left(\frac{\pi}{\alpha_i}\right)^{3/2}.
\label{eq:Scorr}
\end{equation}

In this work, we use the model of Ref.~\cite{CiofidegliAtti:1995qe} for the shape of the CORR SF, and fix its normalization by that of the MF part. $P_{\rm CORR}$ of Eq.~\eqref{eq:pcorr} is multiplied by a constant such that $S_{\rm CORR}=1-\sum_\alpha S_\alpha$, as required by Eq.~\eqref{eq:norm}. The rescaling concerns only the relative weight of the MF and CORR contributions. The original, labeled ORIG, and modified CORR strengths are presented in Table~\ref{tab:strengths}.

Since only $pn$ pairs are included, the relation $Z\,S^p_{\rm CORR}=N\,S^n_{\rm CORR}$ would be expected for asymmetric nuclei. It is satisfied only approximately, because the CORR strength is fixed separately for protons and neutrons from their MF spectroscopic strengths: for $^{40}$Ar, $Z\,S^p_{\rm CORR}=2.39$ and $N\,S^n_{\rm CORR}=2.88$. This normalization is retained because it ensures that each SF is normalized to unity, and a fully consistent treatment of the pair counting is left for future work.

\begin{table}[b]
\caption{MF and CORR strengths per nucleon of the target nuclei considered in this work. $S^{\rm ORIG}_{\rm CORR}$ is the CORR
strength of the model of Ref.~\cite{CiofidegliAtti:1995qe}, and
$S_{\rm CORR}/S^{\rm ORIG}_{\rm CORR}$ the factor by which $P_{\rm CORR}$ is rescaled.}
\label{tab:strengths}
\begin{ruledtabular}
\begin{tabular}{llcccc}
Nucleus & $\tau$ & $S_{\rm MF}$ & $S_{\rm CORR}$ & $S^{\rm ORIG}_{\rm CORR}$ & $S_{\rm CORR}/S^{\rm ORIG}_{\rm CORR}$\\
\hline
$^{12}$C  & $p$ & 0.867 & 0.133 & 0.195 & 0.684\\
          & $n$ & 0.867 & 0.133 & 0.195 & 0.684\\
          \hline
$^{16}$O  & $p$ & 0.824 & 0.176 & 0.200 & 0.880\\
          & $n$ & 0.825 & 0.175 & 0.200 & 0.877\\
          \hline
$^{40}$Ar & $p$ & 0.867 & 0.133 & 0.200 & 0.667\\
          & $n$ & 0.869 & 0.131 & 0.200 & 0.655\\
\end{tabular}
\end{ruledtabular}
\end{table}

\subsection{Kinematics of the correlated nucleon}
\label{subsubsec:kinematics}

\begin{figure*}[t]
\centering\includegraphics[width=\textwidth]{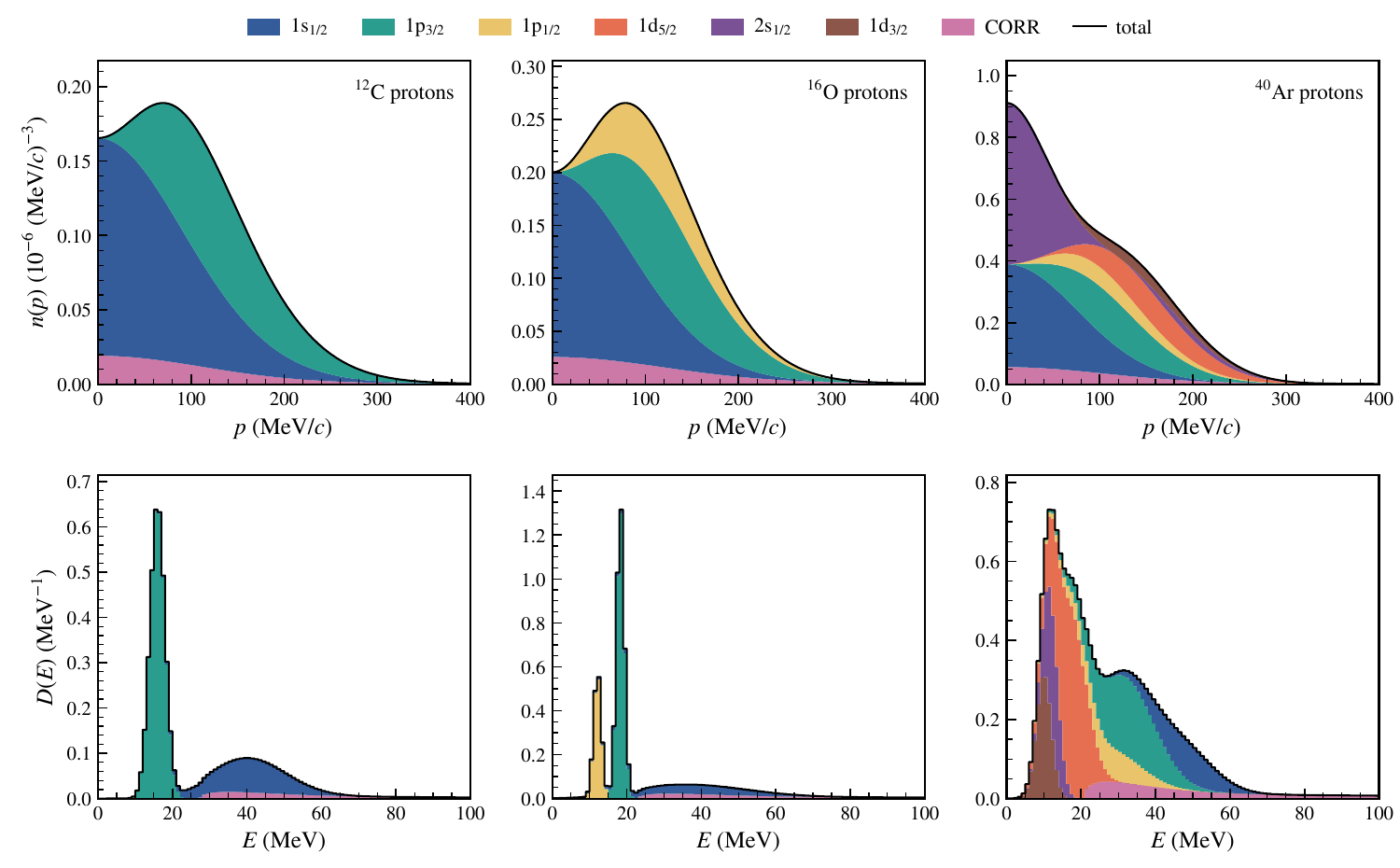}
\caption{Proton SFs of $^{12}$C, $^{16}$O, and $^{40}$Ar, projected onto the
momentum (top), and the removal energy (bottom), Eq.~\eqref{eq:projections}. The shaded areas show the CORR part and the contributions of the individual RMF shells.}
\label{fig:sfprotons}
\end{figure*}

For an event sampled from the CORR component, $\mathbf{p}$ and $E$ are first generated from $P_{\mathrm{CORR}}(\mathbf{p},E)$. For the sampled values of $\mathbf{p}$ and $E$, the momentum $\mathbf{h}$ of the CORR partner is then generated from the corresponding distribution defined by the integrand of Eq.~\eqref{eq:pcorr}. The energy-conserving $\delta$ function in Eq.~\eqref{eq:pcorr} has a simple geometric
interpretation. The momentum of the partner relative to the $(A-2)$ system is $\mathbf{q}=\mathbf{h}+\mathbf{p}/(A-1)$, so that Eq.~\eqref{eq:TA1} reads
$T_{A-1}=q^2/(2\mu)$, and the $\delta$ function fixes $|\mathbf{q}|=q_0\equiv[2\mu(E-\Ethr)]^{1/2}$. For given $(\mathbf{p},E)$, the partner momentum lies on a sphere of radius $q_0$ centered at $-\mathbf{p}/(A-1)$
(see Fig.~\ref{fig:geometry}).  Using the direction $\hat{\mathbf{n}}$ of
$\mathbf{q}$, which corresponds to exactly one
$\mathbf{h}$, the Jacobian becomes constant. The generation of CORR nucleon kinematics following the model of Ref.~\cite{CiofidegliAtti:1995qe} in a MC generator was first introduced in \textsc{NuWro} previously in Ref.~\cite{Ankowski:2025umq} for the $^{40}$Ar SF. In this work, for all three nuclei, it is sampled with the algorithm described in Sec.~\ref{subsec:mc_algorithm}.

To illustrate the resulting pair kinematics, Fig.~\ref{fig:corr_partner_kinematics} shows the mean values (central lines) and central 68\% intervals (bands) of $h/p$, the angle between the struck and partner nucleon momenta $\cos\theta_{ph}$, and the pair CM momentum $K$ as functions of the struck nucleon momentum $p$. At low $p$, the partner momentum is governed by the CM motion of the pair rather than by $p$.
Mean $h$ remains finite for $p\to0$, so that $\langle h/p\rangle$ grows as
$1/p$ and most partners are faster than the struck nucleon; the distribution of the opening
angle becomes isotropic; and $\langle K\rangle$ lies well below the mean of $n_{\rm cm}$, $2/\sqrt{\pi\alpha_{\rm cm}}=223$, 203, and 225~MeV/$c$ for $^{12}$C, $^{16}$O, and $^{40}$Ar,
because a slow struck nucleon selects pairs with small CM momenta. In the transition region, where the two terms of Eq.~\eqref{eq:corr_onebody} exchange roles of dominance, $\langle\cos\theta_{ph}\rangle$ drops steeply and the spread of $h/p$ is largest. The minimum of $\langle h/p\rangle$ and the maximum of $\langle K\rangle$ only reflect the two-Gaussian parametrization of $n_1$ and should not be over-interpreted. At high $p$, the partner recoils nearly back-to-back at 800~MeV/$c$, for $^{12}$C 84\% of the partners are emitted within about $20^\circ$ of the direction opposite to $\mathbf{p}$ and $\langle h/p\rangle$ approaches a value slightly below unity, the difference being carried by the pair CM momentum. The characteristic SRC picture of two nucleons with comparable momenta in opposite directions is thus not imposed, but emerges organically from the underlying model. $^{12}$C and $^{40}$Ar give very similar results, whereas $^{16}$O, owing to its larger $\alpha_{\rm cm}$ (see Table~\ref{tab:corr_parameters}) shows a stronger angular correlation at low $p$ and smaller CM momenta. These differences are small compared with the event-by-event spread: the bands of the three nuclei overlap almost entirely. 

We characterize the CORR pair kinematics by two fractions of the CORR strength
in a given momentum range: $\mathcal{P}_{\rm b-b}$, the fraction of configurations
in which the partner recoils back to back, $\cos\theta_{ph}<-0.8$ (i.e., within
about $37^\circ$ of $-\hat{\mathbf{p}}$), and $\mathcal{P}_{\rm eq}$, the fraction
in which the two nucleons have comparable momenta, $0.8\,p<h<1.2\,p$.
Integrated over $0<p<800$~MeV/$c$, $\mathcal{P}_{\rm b-b}=0.46$--0.55 and
$\mathcal{P}_{\rm eq}=0.37$--0.41 (see Table~\ref{tab:fractions}), compared with
$\mathcal{P}_{\rm b-b}=0.10$ for an isotropic distribution of the partner
direction. These integrated values are dominated by low momenta. Owing to the first term of $n_1(p)$, a large part of the CORR strength resides at momenta comparable to the Fermi momentum: of the CORR strength at
$p<800$~MeV/$c$, 52--57\% lies at $p<300$~MeV/$c$. Restricting the integration to $p>300$~MeV/$c$ gives $\mathcal{P}_{\rm b-b}=0.81$--0.85 and $\mathcal{P}_{\rm eq}=0.52$--0.55, in
line with the characteristic SRC picture.

\begin{table}[t]
\caption{Fractions of CORR configurations satisfying a strong back-to-back condition,
$\cos\theta_{ph}<-0.8$ ($\mathcal{P}_{\rm b-b}$), and a comparable-momentum condition,
$0.8\,p<h<1.2\,p$ ($\mathcal{P}_{\rm eq}$), integrated over $0<p<800$~MeV/$c$ and over
$300<p<800$~MeV/$c$.}
\label{tab:fractions}
\begin{ruledtabular}
\begin{tabular}{lcccc}
 & \multicolumn{2}{c}{$0<p<800$~MeV/$c$} & \multicolumn{2}{c}{$300<p<800$~MeV/$c$}\\
Nucleus & $\mathcal{P}_{\rm b-b}$ & $\mathcal{P}_{\rm eq}$ & $\mathcal{P}_{\rm b-b}$ & $\mathcal{P}_{\rm eq}$\\
\hline
$^{12}$C  & 0.463 & 0.373 & 0.808 & 0.519\\
$^{16}$O  & 0.554 & 0.410 & 0.851 & 0.554\\
$^{40}$Ar & 0.499 & 0.389 & 0.823 & 0.528\\
\end{tabular}
\end{ruledtabular}
\end{table}

\begin{figure*}[t]
\centering
\includegraphics[width=\textwidth]{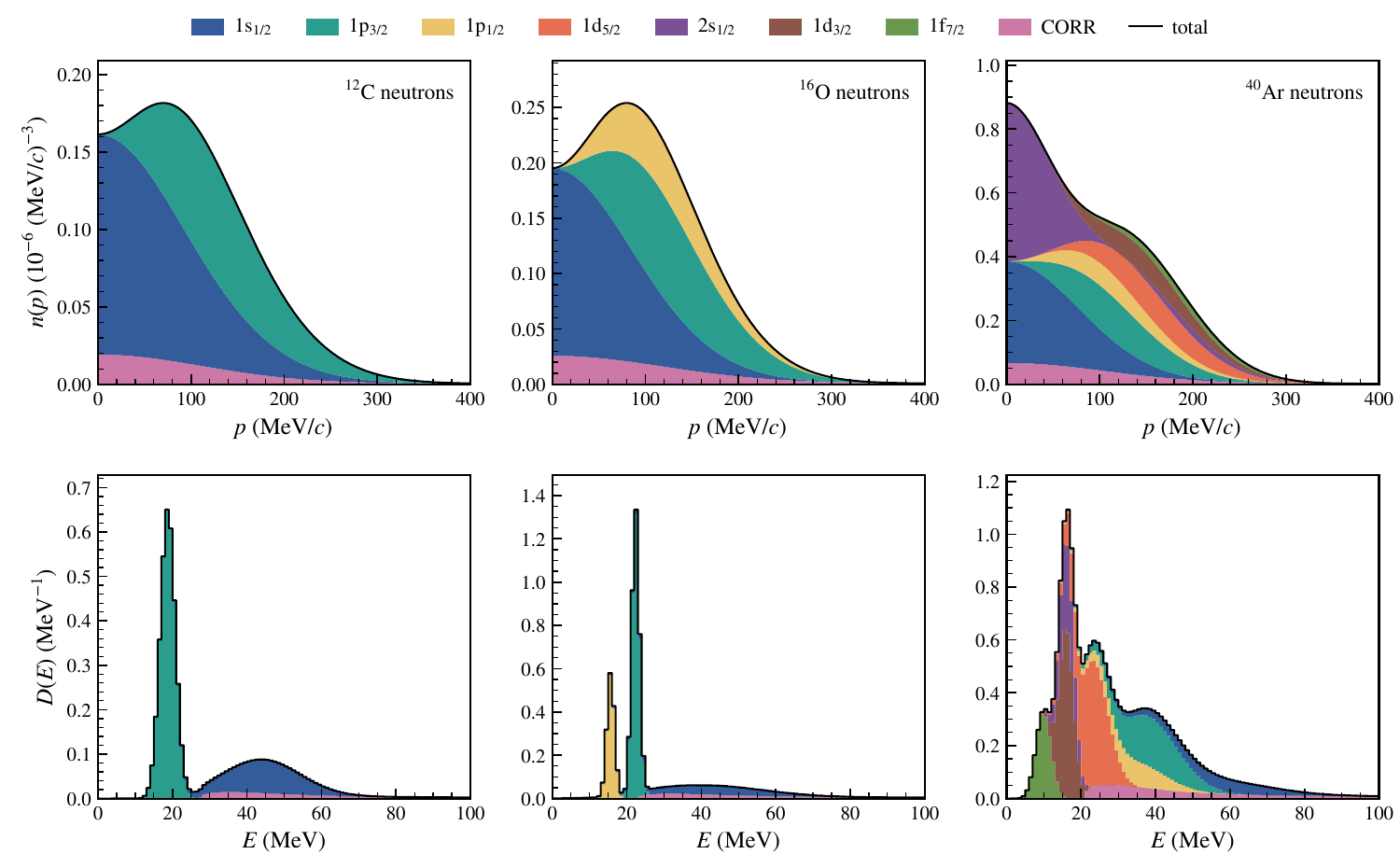}
\caption{Same as Fig.~\ref{fig:sfprotons} but for neutrons.}
\label{fig:sfneutrons}
\end{figure*}

\section{Construction of Spectral functions}
\label{sec:sf-construction}

\subsection{Construction of mean-field component}
The construction of the MF SF, detailed in Sec.~\ref{sec:MF-component}, required changes to take into account the two-component nature of the RMF wavefunctions. In order to transform the RMF wavefunction into momentum space and construct the shell-dependent nucleon momentum distributions, the upper and lower radial components are transformed separately using spherical Bessel functions, $j_{l}(kr)$, following:
\begin{equation}
    \begin{split}
        & \tilde{G}_{\alpha}(p) = \sqrt{\frac{2}{\pi}} \int_{0}^{\infty} dr~r\,G_{\alpha}(r)\,j_{l}(pr) \\
        & \tilde{F}_{\alpha}(p) = \sqrt{\frac{2}{\pi}} \int_{0}^{\infty} dr~r\,F_{\alpha}(r)\,j_{l'}(pr).
    \end{split}
\end{equation}
Here $l$ is the orbital angular momentum quantum number. Note that the lower radial component is transformed with $l{'}$ given by $l' = 2j-l$.

\begin{figure*}[t]
\centering\includegraphics[width=\textwidth]{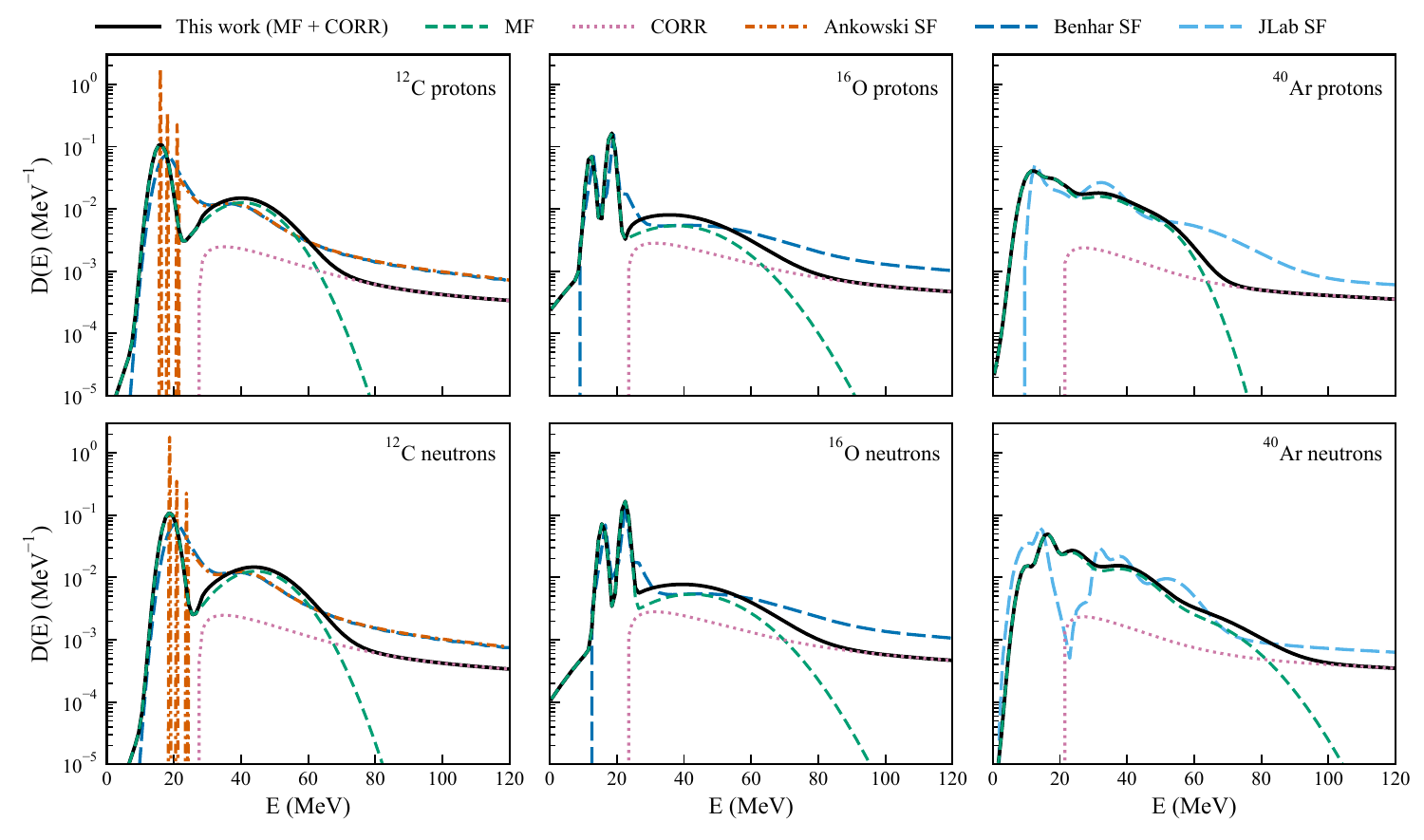}
\caption{Removal-energy distributions of protons and neutrons in
$^{12}$C, $^{16}$O, and $^{40}$Ar. The SFs of this work (solid black lines) are shown together with
their MF (green dashed) and CORR (pink dotted) contributions. They are compared with the
SFs of Benhar \emph{et al.}~\cite{PhysRevD.72.053005} for $^{12}$C and $^{16}$O and of
Ankowski \emph{et al.}~\cite{PhysRevC.110.054612} for $^{12}$C, and with the JLab SFs of $^{40}$Ar~\cite{PhysRevD.105.112002, JeffersonLabHallA:2022ljj}.}
\label{fig:SF_comp}
\end{figure*}

The spin-averaged momentum distribution of each shell is then given as 
\begin{equation}
    n_{\alpha}(p) = \frac{1}{4\pi} \big(|\tilde{G}_{\alpha}(p)|^{2} + |\tilde{F}_{\alpha}(p)|^{2} \big),
    \label{eq:rmf_momentum_density}
\end{equation}
such that 
\begin{equation}
    4\pi \int_{0}^{\infty} dp~p^{2}n_{\alpha}(p) = 1.
    \label{eq:rmf_momentum_density_norm}
\end{equation}

As stated in Sec.~\ref{sec:MF-component}, the MF contribution to the nuclear hole spectral function is constructed using the momentum distributions, $n_{\alpha}(p)$ of each shell together with a corresponding removal energy profile $F_{\alpha}$ and a spectroscopic factor $S_{\alpha}$ of Eq.~\eqref{eq:Salpha} for the given shell. 

\subsection{Removal energy profiles and shell occupancies}
The RMF framework is a pure independent particle shell model and provides discrete single-particle energy eigenvalues for each shell. To better describe the fragmentation and broadening of the shell strengths, the missing-energy distributions of each shell are modeled with Gaussian functions using the same parameterization of~\cite{McKean:25}.
\begin{equation}
F_\alpha(E-E_\alpha)=\frac{1}{\sqrt{2\pi}\,\sigma_\alpha}
\exp\!\left[-\frac{(E-E_\alpha)^2}{2\sigma_\alpha^2}\right].
\end{equation}

Here, central values, $E_{\alpha}$, are given by the RMF single-particle solutions with the least-bound shell is shifted to the single-nucleon separation energy. The widths $\sigma_\alpha$ and the spectroscopic factors $Z_\alpha$, which enter $S_\alpha$ through Eq.~\eqref{eq:Salpha}, are taken from Ref.~\cite{McKean:25}. The MF part thus carries the strength
$S_{\rm MF}=\sum_\alpha S_\alpha$, and the remaining strength, $1-S_{\rm MF}$, is assigned to the CORR part, as described in Sec.~\ref{subsec:norm}.

\subsection{Construction of the correlated component}
 The integral over $\mathbf{h}$ in Eq.~\eqref{eq:pcorr} can be
performed analytically. Using the variables of Sec.~\ref{subsec:mc_algorithm}, one obtains
\begin{multline}
P_{\rm CORR}(\mathbf{p},E)=2\pi\mu q_0\,\frac{C_A}{4\pi}\left(\frac{\alpha_{\rm cm}}{\pi}\right)^{3/2}
\sum_{i=1}^{2}A_iG_i\,\frac{2\sinh\beta_i}{\beta_i}\\
\times\theta\big(E-\Ethr\big),
\label{eq:Pcorrclosed}
\end{multline}
with $q_0$ defined in Sec.~\ref{subsubsec:kinematics} and $G_i$, $\beta_i$ in Eq.~\eqref{eq:betaW}.

\subsection{Spectral function tables}

For each nucleus and nucleon isospin, the SFs are tabulated on a common grid, $0.5\le p\le994.5$~MeV/$c$ and $0.5\le E\le794.5$~MeV with steps of 1~MeV, separately for every MF shell, for the total MF part, and for the CORR part. Figures~\ref{fig:sfprotons} and \ref{fig:sfneutrons} show the SFs of protons and neutrons used in this work, projected onto \(p\) and \(E\),
\begin{align}
n^\tau(p)&=N_\tau\int dE\,P^\tau(\mathbf{p},E),\nonumber\\
D^\tau(E)&=N_\tau\int d^3p\,P^\tau(\mathbf{p},E),
\label{eq:projections}
\end{align}
normalized to the number of nucleons with isospin $\tau$.

\section{Implementation in NEUT and NuWro}
\label{sec:sf-gen-implementation}
\subsection{NuWro}

\textsc{NuWro}~\cite{Juszczak:2005zs} is a MC event generator developed primarily by the neutrino theory group at the University of Wrocław for simulations of lepton--nucleus scattering in the energy range relevant to accelerator-based neutrino experiments. \textsc{NuWro} includes several interaction mechanisms such as quasielastic (QE)~\cite{LLEWELLYNSMITH1972261}, hyperon production
(HYP), resonance excitation (RES)~\cite{Yan:2024kkg}, deep-inelastic scattering (DIS), 2p2h channel i.e. meson-exchange currents (MEC)~\cite{PhysRevD.111.036032}, coherent pion production (COH) and neutrino–electron scattering (EL). For QE interactions, \textsc{NuWro} offers various approaches to describe the nuclear initial state such as the global and local Fermi gas, momentum-- and density--dependent potentials~\cite{Juszczak:2003zw}, and a SF framework available for $^{12}$C, $^{16}$O, $^{40}$Ar, and \(^{56}\)Fe. In the SF framework, the initial momentum and removal energy of the struck nucleon are sampled from the tabulated nuclear SFs. The FSI framework in the QE channel follows from Ref.~\cite{Ankowski:2025umq}. The generated primary hadronic state is subsequently propagated through the residual nucleus using \textsc{NuWro}'s intranuclear cascade (INC) model~\cite{PhysRevC.86.015505,PhysRevC.100.015505}. 

In the current public release of \textsc{NuWro}, tagged as version 25.11.1, the SFs of $^{12}$C, $^{16}$O and $^{56}$Fe are stored as single tables, without separating the MF and CORR contributions, and an ad hoc back-to-back approximation was assigned to describe SRC partner kinematics and the phase-space responsible for SRC were selected using phenomenological kinematic cuts with no underlying physical model, see App.~\ref{app:legacy}. For $^{40}$Ar, Ref.~\cite{PhysRevD.109.073004} implemented the SF determined from the JLab E12-14-012 $(e,e'p)$ data, and in a following work, see Ref.~\cite{Ankowski:2025umq}, MF and CORR contributions were stored separately with a significant improvement of the kinematics of CORR nucleon at the primary interaction vertex following the model of Ref.~\cite{CiofidegliAtti:1995qe}.  In the present work, we add another option in \textsc{NuWro}'s SF framework where we store the SFs of $^{12}$C, $^{16}$O and $^{40}$Ar calculated in this work, with separated shell-resolved MF and CORR tables stored under the same consistent framework.

\subsection{NEUT}
NEUT is a neutrino event generator that is maintained in-house by the T2K and SK experiments and will also be used by the HK experiment. This work was implemented in NEUT~6.2.0. For the QE channel, NEUT also comes equipped with various nuclear models to describe the initial state, such as: global and local Fermi gas models, a SF framework based on Benhar \textit{et al.}
 for $^{12}$C, $^{16}$O and \(^{56}\)Fe~\cite{PhysRevD.72.053005}, Ankowski \textit{et al.} for $^{12}$C~\cite{PhysRevC.110.054612} and can also use a full RMF description when using the implemented RDWIA models~\cite{McKean:25}. Note that for the neutral-current channel, the RDWIA framework is not available, and no SF for $^{40}$Ar was available in NEUT prior  to this work. The two-particle-two-hole (2p2h) channel is based on Refs.~\cite{Nieves11, Nieves12b} with corrections from Ref.~\cite{Bourguille:2021} and the pion production model is the Rein-Sehgal model with added lepton mass corrections~\cite{Rein:1980wg, PhysRevD.76.113004, LepMassEff-Graczyk-Sobczyk-PhysRevD.77.053003}. The 2p2h channel also contains the three-particle-three-hole contribution as described in Ref.~\cite{PhysRevD.111.036032}. Also included but of smaller importance in this work are the COH and DIS channels. The generated hadronic state is propagated through NEUT's INC~\cite{NEUT:Hayato2021}.

\subsection{Monte Carlo algorithm}
\label{subsec:mc_algorithm}

The initial state of the struck nucleon is generated from the SF
in the following steps:

\begin{enumerate}
    \item The SF component is selected: CORR with probability $S_{\rm CORR}$, see Table~\ref{tab:strengths}, and MF otherwise.
    \item The struck nucleon's initial momentum $p$ is sampled from the momentum distribution of the selected component.
    \item The removal energy $E$ is sampled from the conditional distribution at this $p$.
    \item For MF events, the shell $\alpha$ is chosen with probability
$S_\alpha n_\alpha(\mathbf{p})F_\alpha(E-E_\alpha)/P_{\rm MF}(\mathbf{p},E)$, and the shell tag is stored in the event record.
\end{enumerate}

For CORR events, the momentum of the partner
nucleon is generated in addition. The partner momentum is distributed
according to the integrand of Eq.~\eqref{eq:pcorr} at fixed $(\mathbf{p},E)$,
\begin{multline}
f(\mathbf{h})\propto\delta\!\left(E-\Ethr-T_{A-1}\right)\\
\times n_{\rm cm}\big(|\mathbf{p}+\mathbf{h}|\big)\,n_{\rm rel}\big(|\mathbf{p}-\mathbf{h}|/2\big).
\label{eq:fp2}
\end{multline}

The $\delta$ function confines $\mathbf{h}$ to a sphere as described in Sec.~\ref{subsubsec:kinematics}. In this work, we sample the direction
$\hat{\mathbf{n}}$ of the momentum of the partner relative to the $(A-2)$ system,
$\mathbf{q}=\mathbf{h}+\mathbf{p}/(A-1)$. We write
\begin{equation}
\mathbf{h}=q_0\,\hat{\mathbf{n}}-\frac{\mathbf{p}}{A-1},
\label{eq:p2q}
\end{equation}

so that the $\delta$ function in Eq.~\eqref{eq:fp2} is satisfied for every direction
$\hat{\mathbf{n}}$. Each direction corresponds to exactly one $\mathbf{h}$, and the Jacobian
is $d^3h\,\delta(E-\Ethr-T_{A-1})=\mu q_0\,d\Omega_{\hat{\mathbf{n}}}$. We
parametrize $\hat{\mathbf{n}}$ by $u=\hat{\mathbf{n}}\cdot\hat{\mathbf{p}}$ and the azimuthal angle $\phi$ around $\mathbf{p}$. With 

\begin{equation}
    c=\frac{(A-2)p}{(A-1)}, \quad d=\frac{Ap}{(A-1)},
    \label{eq:cd}
\end{equation}

we have

\begin{equation}
|\mathbf{p}+\mathbf{h}|^2=c^2+q_0^2+2cq_0 u,\,
|\mathbf{p}-\mathbf{h}|^2=d^2+q_0^2-2dq_0 u,
\label{eq:KQ}
\end{equation}

and the conditional distribution of $u$ is a sum of two exponentials,

\begin{equation}
f(u)=\frac{\sum_iA_iG_i\,e^{\beta_iu}}{W_1+W_2},\quad -1\le u\le1,
\label{eq:fu}
\end{equation}

where

\begin{gather}
\beta_i=q_0\left(\frac{\alpha_id}{2}-2\alpha_{\rm cm}c\right),\quad
W_i=A_iG_i\,\frac{2\sinh\beta_i}{\beta_i},\nonumber\\
G_i=\exp\left[-\alpha_{\rm cm}\left(c^2+q_0^2\right)-\frac{\alpha_i}{4}\left(d^2+q_0^2\right)\right].
\label{eq:betaW}
\end{gather}

The partner momentum is then generated as follows:

\begin{enumerate}
\item $q_0$ (Sec.~\ref{subsubsec:kinematics}), $c$, $d$, see Eq.~\eqref{eq:cd}, and $\beta_i$, $G_i$, $W_i$, see Eq.~\eqref{eq:betaW}, are computed.
\item One of the two exponentials in Eq.~\eqref{eq:fu} is chosen, the $i$th with
probability $W_i/(W_1+W_2)$, where $W_i$ is its integral over $-1\le u\le1$.
\item $u$ is obtained by inverting the cumulative distribution of $e^{\beta_iu}$ on $[-1,1]$,
\begin{equation}
u=\frac{1}{\beta_i}\ln\left[e^{-\beta_i}+r\left(e^{\beta_i}-e^{-\beta_i}\right)\right],
\label{eq:uinv}
\end{equation}
where $r$ is uniformly distributed in $[0,1)$; for $\beta_i\to0$, $u=2r-1$.
\item $\phi$ is sampled uniformly in $[0,2\pi)$, $\hat{\mathbf{n}}$ is constructed in a frame
with the $z$ axis along $\mathbf{p}$, and $\mathbf{h}$ follows from Eq.~\eqref{eq:p2q}.
\end{enumerate}

Integrating the numerator of Eq.~\eqref{eq:fu} over $u$ and $\phi$ gives the closed
form of Eq.~\eqref{eq:Pcorrclosed}. 

\subsection{Comparison with other spectral functions}
\label{subsec:comp_sf}

We compare the SFs of this work with those used so far in the two generators: the SFs of
Benhar \textit{et al.}~\cite{SF:BENHAR1994493} for $^{12}$C and $^{16}$O, the $^{12}$C SF of
Ankowski \textit{et al.}~\cite{PhysRevC.110.054612}, and, in \textsc{NuWro}, the JLab SFs of
$^{40}$Ar~\cite{PhysRevD.105.112002,JeffersonLabHallA:2022ljj}. The differences in the removal-energy distributions are displayed in Fig.~\ref{fig:SF_comp} and a comparison of total CCQE cross-sections as a function of neutrino energy is presented in Fig.~\ref{fig:B1}. Generally the SFs of this work predict slightly larger cross sections than the other SFs mainly because of a smaller CORR strength: a CORR nucleon is deeply bound and far off its mass shell, it contributes less to the QE cross section than an MF nucleon. Figure~\ref{fig:NEUT_SF_kinematic_comp} shows how these differences propagate to flux-averaged observables
for $\nu_\mu$ CCQE scattering on $^{12}$C with the T2K ND280 flux in \textsc{NEUT}: the
momentum of the struck nucleon at the primary vertex, $p_N$, and the muon momentum, $k_l$. The three SFs give practically identical distributions: the choice among these SFs affects these observables mainly through an overall normalization of 1--2\%. 

\subsection{Comparisons between NuWro and NEUT implementations}
\begin{figure}[t]
    \centering
\includegraphics[width=\columnwidth]{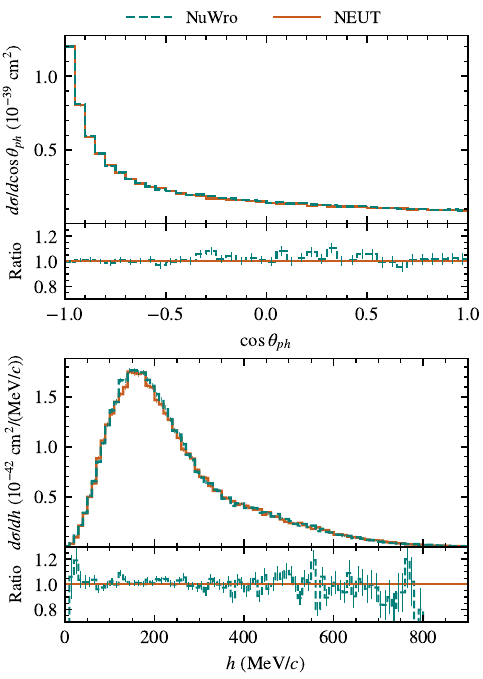}
\caption{CORR events in $\nu_\mu$ CCQE scattering on $^{12}$C at $E_\nu=1$~GeV in \textsc{NuWro} and \textsc{NEUT},
with Pauli blocking and other nuclear effects turned off: cosine of the opening angle between the
struck nucleon and the partner, $\cos\theta_{ph}$ (top), and partner momentum $h$ (bottom). Lower panels: ratio \textsc{NuWro}/\textsc{NEUT}; error bands show the \textsc{NEUT} statistical uncertainty.}

    \label{fig:neut_nuwro}
\end{figure}

This work was implemented in \textsc{NEUT} and \textsc{NuWro} simultaneously and so a cross validation was required. For this validation,
we generate $\nu_\mu$ CCQE events on $^{12}$C with a monoenergetic beam of
$E_\nu=1$~GeV, with Pauli blocking and other nuclear effects turned off. Figure~\ref{fig:neut_nuwro} shows, for the CORR events, the distributions of the cosine of
the opening angle between the struck nucleon and the partner, $\cos\theta_{ph}$, and of the
partner momentum, $h$. The two generators agree in normalization and shape. The CORR cross sections agree to \(\sim\)1\%, and the means agree to within about 1~MeV/$c$. The remaining differences are attributed to other unseen differences in the SF frameworks between the two generators.

\section{Comparison to experimental measurements}
\label{sec:data-comps}
To obtain an initial benchmark of the SFs, we first compare to inclusive $(e,e')$ electron scattering data. These data would highlight any modeling choices, such as the removal-energy profile, that cause our results to not agree with the data. $(e,e')$ data, by virtue of using electrons as a probe, contain no flux-averaging and no axial-vector contribution to the hadronic current, allowing a clean benchmark.
We found that semi-inclusive neutrino cross-section measurements with a single detected proton from MicroBooNE~\cite{MicroBooNE:2023cmw},  T2K~\cite{T2K2018:TKI:PhysRevD.98.032003} and MINERvA~\cite{MINERvA2018:PhysRevLett.121.022504, MINERvA2020:PhysRevD.101.092001} were not sensitive to SRC modeling differences. The MicroBooNE CC1$\mu$2p0$\pi$ measurement is a dedicated sample containing two final-state protons and therefore offers a better opportunity to identify  differences in SRC modeling~\cite{MicroBooNE:2022emb}. Additionally, the monoenergetic missing-energy differential cross-section measurement from the JSNS$^{2}$ experiment was used~\cite{KDAR:Marzec:2025}. 

\begin{figure*}
\centering\includegraphics[width=\textwidth]{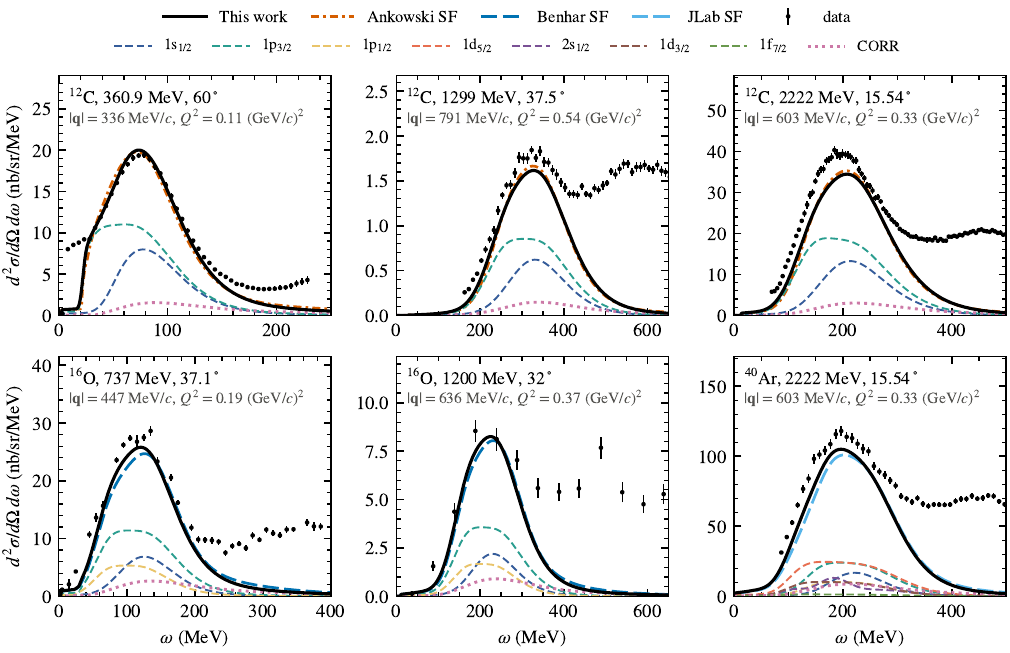}
    \caption{Inclusive electron-scattering cross sections $d^2\sigma/d\Omega\,d\omega$ for
$^{12}$C (top), $^{16}$O (bottom left and middle), and $^{40}$Ar (bottom right). Each panel gives the beam energy and scattering angle,
together with $|\mathbf{q}|$ and $Q^2$ at the QE peak. The solid black lines show the QE cross sections
obtained in \textsc{NuWro} with the SFs of this work, and the dashed colored lines and dotted pink
line show their decomposition into the individual RMF shells and the CORR part. They are
compared with the results obtained with the SF of Ankowski \textit{et al.}
for $^{12}$C~\cite{PhysRevC.110.054612}, of Benhar \textit{et al.} for $^{16}$O~\cite{SF:BENHAR1994493}, and with the JLab
SFs for $^{40}$Ar~\cite{PhysRevD.105.112002,JeffersonLabHallA:2022ljj}. The data are from Refs.~\cite{Barreau:1983ht, PhysRevLett.62.1350, PhysRevC.100.054606,PhysRevC.35.1063, Anghinolfi:1996vm, PhysRevC.99.054608}. }
    \label{fig:elec}
\end{figure*}

\subsection{Inclusive electron scattering data}

We test the SFs of this work with inclusive electron scattering measurements using \textsc{NuWro}, in its electron mode~\cite{Zmuda:2015twa}.  
Figure~\ref{fig:elec} shows three kinematics of $^{12}$C, two of $^{16}$O, and one of $^{40}$Ar,
with $|\mathbf{q}|\approx340$--790~MeV$/c$ and $Q^2\approx0.1$--0.5~(GeV$/c)^2$ at the QE peak. We see very small differences compared to the other SFs tested. Also shown are the breakdowns by nuclear shell; this provides information on specific shell contributions to the overall $(e,e')$ cross section that have not previously been available with other SFs.

\begin{figure*}
\centering\includegraphics[width=\textwidth]{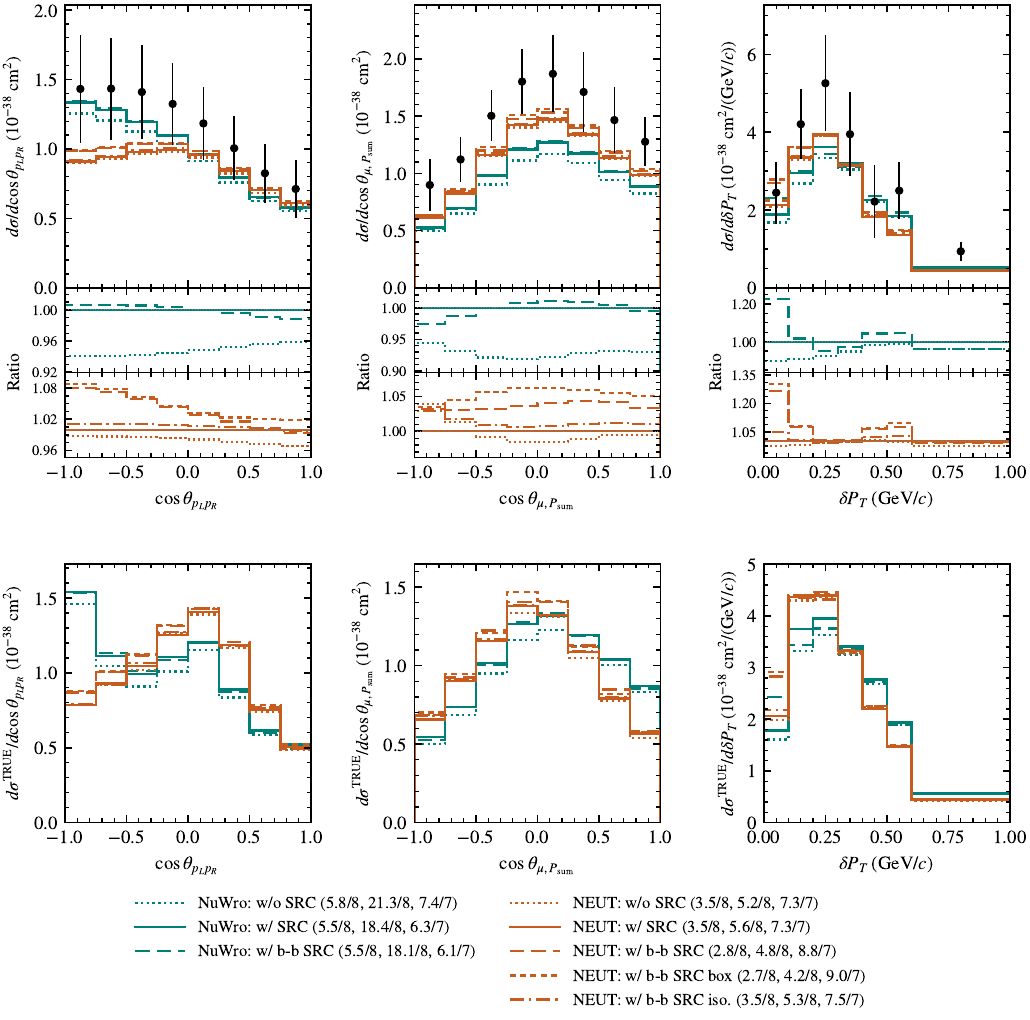}
   \caption{MicroBooNE CC1$\mu$2p0$\pi$ cross sections on $^{40}$Ar as functions of $\cos\theta_{p_Lp_R}$ (left),
$\cos\theta_{\mu,P_{\rm sum}}$ (middle), and $\delta P_T$ (right), compared with \textsc{NuWro} (teal) and
\textsc{NEUT} (orange) predictions with the SF of this work: without SRC (dotted), with SRC (solid), and with b-b SRC
(long dashed); for \textsc{NEUT}, also the legacy box (short dashed) and iso.\ (dash-dotted) prescriptions
(App.~\ref{app:legacy}). Top: predictions regularized with $A_C$, compared with the data; the strips below show the ratio
of each prediction to that with SRC of the same generator (\textsc{NuWro} upper, \textsc{NEUT} lower). Bottom: true
predictions. The $\chi^2$/ndf values for the three distributions are given in the legend.}
    \label{fig:cc2p}
\end{figure*}

\subsection{MicroBooNE CC$1\mu2p0\pi$ measurement}
To investigate the effect of SRC modeling on exclusive final states, we compare the predictions of this work using \textsc{NuWro} and NEUT against the MicroBooNE CC$1\mu2p0\pi$ differential cross-section measurement on $^{40}$Ar with exactly one muon ($0.1<|\mathbf{p}_\mu|<1.2$~GeV/$c$), exactly two protons
($0.3<|\mathbf{p}|<1.0$~GeV/$c$), no neutral pions, and no charged pions above
65~MeV/$c$ in the final state. Three observables are reported: the opening angle
between the leading and recoil protons, $\cos\theta_{p_Lp_R}$, where $p_L$ and $p_R$ are
ordered by momentum; the angle between the muon and the summed proton momentum
$\mathbf{P}_{\rm sum}=\mathbf{p}_L+\mathbf{p}_R$, $\cos\theta_{\mu,P_{\rm sum}}$; and the
transverse momentum imbalance
\begin{equation}
\delta P_T=\left|\mathbf{p}^{\,\mu}_T+\mathbf{p}^{\,L}_T+\mathbf{p}^{\,R}_T\right| ,
\label{eq:dpt}
\end{equation}
where the subscript $T$ denotes the components transverse to the beam. The
data are unfolded with the Wiener-SVD method~\cite{Tang:2017rob}, so the predictions are
smeared with the regularization matrix $A_C$ before they are compared with the data. To distinguish between predictions in true
variables from regularized quantities, we use a label TRUE. In both \textsc{NuWro} and \textsc{NEUT}, the dipole form of the axial form factor with an axial mass of 1.026~GeV~\cite{Bernard:2001rs} has been used.

In a CC interaction on a neutron from the CORR part of the SF, the partner of the struck nucleon is, in a
$pn$ pair, a proton, so the primary interaction vertex already contains two protons. All predictions use
the SF of this work. In \textsc{NuWro}, the struck nucleon is drawn from the full SF and either no partner
is emitted (w/o SRC), the partner is sampled from the model of this work (w/ SRC), or
$\mathbf{h}=-\mathbf{p}$ is attached to the same CORR events (w/ b-b SRC), so that the last two differ
only in the partner kinematics; we call the two partners ``realistic'' and ``b-b''. \textsc{NEUT} provides
the same three predictions and, in addition, the two legacy prescriptions of App.~\ref{app:legacy}, with the \textsc{NEUT} default prediction using the
box cut (w/ b-b SRC box) and with a partner isospin-dependent kinematic threshold (w/ b-b SRC iso.).

Figure~\ref{fig:cc2p} compares the predictions with the data, and the $\chi^2$ values are collected in
Table~\ref{tab:cc2p_chi2}. In general, the differences between generators are larger than the variations within a generator choosing different SRC models. \textsc{NEUT} gives the lower $\chi^2$ in both angular distributions, while \textsc{NuWro} underestimates $\cos\theta_{\mu,P_{\rm sum}}$ for every prescription;
for $\delta P_T$, both generators reproduce the broad shape. \textsc{NuWro} and \textsc{NEUT} predict similar cross sections but very different compositions: QE events make up 19--24\% of the \textsc{NuWro} sample
and 51--54\% of the \textsc{NEUT} one, and QE events without a partner, where the cascade produces the second proton, contribute 2.8 times more in \textsc{NEUT}. Resonance production with an absorbed or undetected pion contributes 46--49\% of the \textsc{NuWro} sample and 11\% for the \textsc{NEUT} sample. MEC contributes about a third of both samples. The difference in the amount of QE contributions comes mostly from how differently the two generators treat FSI. A channel-wise breakdown is presented in App.~\ref{app:channel-breakdown}.

In \textsc{NuWro}, the realistic partner increases the selected cross section by 6.7\% and improves all
three $\chi^2$ values with respect to the ones without SRC. The ratio panels of Fig.~\ref{fig:cc2p} show that the strength is added nearly
uniformly in the angular distributions and mainly at $\delta P_T<0.3$~GeV/$c$. In \textsc{NEUT}, the realistic
partner has a smaller impact on the selected cross section, increasing it by 1.8\%. The differential predictions remain within 4\% of the case without SRC, and the $\chi^2$ values change less than 0.4.
The realistic and b-b partners attached to the same events isolate the effect of the partner kinematics. The two prescriptions differ first in energy conservation. A b-b partner carries
the kinetic energy $T_{\rm b-b}(p)=\sqrt{M^2+p^2}-M$, which is available only if $E\geq E^{(2)}_{\rm thr}+T_{\rm b-b}(p)$, i.e.\ for about half of
the CORR strength, whereas the realistic partner conserves energy for every CORR configuration, as Eq.~(\ref{eq:p2q}) places $\mathbf{h}$ on the sphere fixed by $(p,E)$. They differ, second, in the CM momentum of the pair, and this is what the measurement sees. For a pair that
leaves the nucleus without rescattering, the transverse momentum transfer is balanced by the muon, and Eq.~(\ref{eq:dpt}) reduces to
\begin{equation}
\delta P_T=\left|\mathbf{P}_{{\rm CM},T}\right| ,\qquad \mathbf{P}_{\rm CM}=\mathbf{p}+\mathbf{h} ,
\label{eq:dpt_pcm}
\end{equation}

up to the effect of the nuclear potential. The b-b pairs have $\mathbf{P}_{\rm CM}=0$ and fall in the
first $\delta P_T$ bin, whereas the realistic pairs follow $n_{\rm cm}$, with a median
$|\mathbf{P}_{{\rm CM},T}|$ of 170~MeV/$c$. As a result, the b-b partner places 67\% (\textsc{NuWro}) and
80\% (\textsc{NEUT}) of the added cross section in the first bin, the realistic partner only 15\% and 24\%. Before applying \(A_C\), the b-b prediction exceeds the realistic one by 37\% in the first bin in both generators,
and falls below it between 0.1 and 0.3~GeV/$c$, where the strength has been moved from. The angular distributions, in contrast, are nearly insensitive to the partner kinematics. In both prescriptions the initial pair is close to back to back, and in the final state the struck proton carries the momentum transfer, which dominates both angles. The b-b contribution is only slightly more concentrated
at $\cos\theta_{p_Lp_R}<0$, and the larger $\chi^2$ changes in \textsc{NEUT} follow from the size of the b-b contribution, three times that of the realistic partner. Of the two legacy \textsc{NEUT} prescriptions, the box cut gives the lowest angular
$\chi^2$ values, and the highest for $\delta P_T$, while the one with the kinematic threshold yields $\chi^2$ values close to those of the realistic partner.

The present data cannot clearly distinguish between the different prescriptions, the uncertainties of the cross section being too large to indicate an inconsistency. The $\chi^2$ changes follow mostly from the size of the added cross section, as both
generators lie below the data. The partner adds only 1--7\% to the sample, and the difference between the realistic and b-b partners is confined to the low-$\delta P_T$ region, where the other channels still contribute 41\% (\textsc{NEUT}) to 66\% (\textsc{NuWro}) of the cross section and the cascade can produce the second proton without any partner. It highlights that the exclusive two-proton final state is not uniquely sensitive to SRCs and that it must be considered alongside other multinucleon knockout processes and FSI. It is, however, sensitive to the CM motion of the pair and a measurement with finer bins at low $\delta P_T$ would directly test $n_{\rm cm}$, which the b-b approximation replaces by
$\mathbf{P}_{\rm CM}=0$.

\subsection{JSNS$^{2}$ missing-energy measurement}

\begin{figure}[t]
\centering\includegraphics[width=\columnwidth]{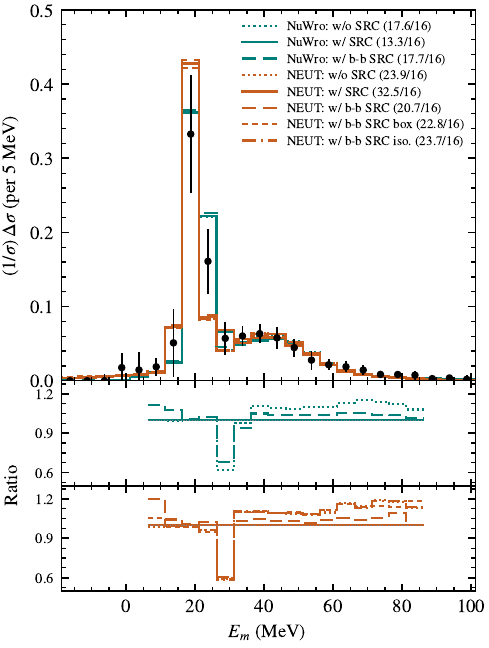}
    \caption{Missing-energy distribution for the JSNS$^2$ measurement compared with \textsc{NuWro} (teal) and
\textsc{NEUT} (orange) predictions with the SF of this work, without SRC (dotted), with SRC (solid), and with b-b SRC (long dashed); for \textsc{NEUT}, also the legacy box
(short dashed) and iso.\ (dash-dotted) prescriptions. The $\chi^2$/ndf values are given in the legend. The lower panels show, for
each generator, the ratio of its predictions to its own prediction with realistic SRC for $6.2\le E_m<86.2$~MeV.}
\label{fig:kdar_nuwro_neut}
    \label{fig:jsns}
\end{figure}

The recent JSNS$^{2}$ measurement of the missing-energy spectrum of $^{12}$C~\cite{KDAR:Marzec:2025} provides another benchmark of the nuclear SFs and SRC modeling in the generators. This measurement is monoenergetic as a result of kaons decaying at rest producing a $\nu_{\mu}$ of energy 235.5~MeV. In order to compare to the measurement, the truth-level information was used to reconstruct the missing-energy per event from the visible energy $E_{\rm vis}=T_\mu+\sum_p T_p$ as
\begin{equation}
E_m = E_\nu - m_\mu + (m_n-m_p) - E_{\rm vis} = 131.2~{\rm MeV} - E_{\rm vis}.
\label{eq:em_kdar}
\end{equation}

Here the summation is over all visible protons given the kinematic selection criteria of the measurement. Due to the low energy of the incident neutrino, Coulomb and nuclear recoil effects are non-negligible. Both Coulomb corrections, using the EMA' procedure~\cite{PhysRevD.109.073004}, and nuclear recoil are present in \textsc{NuWro} but are neglected in the NEUT implementations. The nuclear ground-state models in NEUT have been previously benchmarked against this measurement in Ref.~\cite{PhysRevD:114.012011}. The missing-energy is also sensitive to nuclear shell structure and the redistributed contributions due to FSI. The $\chi^2$
is computed with the full covariance matrix over the 16 bins with $6.2\le E_m<86.2$~MeV.

Figure~\ref{fig:kdar_nuwro_neut} compares the predictions with the data for the same prescriptions as in Fig.~\ref{fig:cc2p}. Both generators reproduce
the two shell peaks, from the $1p_{3/2}$ shell at 16--26~MeV and from the $1s_{1/2}$ shell around
40~MeV, and the differences between them are larger than those between the partner prescriptions. 

The
largest differences are at the $1p_{3/2}$ peak. \textsc{NuWro} places 55\% of its $1p_{3/2}$ events in the
peak bin, $16.2\le E_m<21.2$~MeV, and 33\% in the bin above it, while \textsc{NEUT} places 59\% in the
peak bin and 10\% in each of its neighbors. The shift to higher $E_m$ in \textsc{NuWro} mainly reflects the
recoil energy of the residual nucleus which moves the $1p_{3/2}$ events
with large initial momenta to the bin above the peak. In the region $31.2\le E_m<61.2$~MeV, populated by the $1s_{1/2}$ knockout and by rescattered events, both generators agree with the data within its uncertainty.

The partner prescriptions differ in where the CORR events appear in $E_m$. In a CC interaction on a CORR neutron, the partner is a proton, and if neither
proton rescatters, $E_m\simeq E-T_h$, with $T_h$ the kinetic energy of the partner. Without the partner, $E_m\simeq E$, a broad tail above $E^{(2)}_{\rm thr}=27.4$~MeV. The realistic partner receives exactly the energy available above the threshold, so that all unscattered pairs appear at
$E_m\simeq E^{(2)}_{\rm thr}$, up to a few MeV of recoil. The b-b partner receives energy
$T_{\rm b-b}(p)$, the value for a pair at rest, which ignores the
spread of $E$ at fixed $p$ caused by the CM motion of the pair. The b-b events are therefore scattered
around $E^{(2)}_{\rm thr}$ rather than placed at it: about half of them fall below the threshold, which is
kinematically forbidden, and the rest above it. 

\begin{table*}[tb]
\caption{$\chi^2$/ndf of the predictions for the MicroBooNE CC1$\mu$2p0$\pi$ data and for the JSNS$^2$ missing-energy distribution. Values marked with $^\dagger$ have
$p$-values less than 0.05, i.e.\ they are
disfavored at the 95\% confidence level; all others have $p$-values greater than 0.09. 
}
\label{tab:cc2p_chi2}\label{tab:kdar_chi2}
\footnotesize
\renewcommand{\arraystretch}{1.12}
\begin{ruledtabular}
\begin{tabular}{l l c c c c}
 & & \multicolumn{3}{c}{MicroBooNE CC1$\mu$2p0$\pi$} & JSNS$^2$ \\
\cline{3-5}\cline{6-6}
Generator & Configuration
& $\cos\theta_{p_Lp_R}$ & $\cos\theta_{\mu,P_{\rm sum}}$ & $\delta P_T$ & $E_m$ \\
\hline
\textsc{NuWro} & w/o SRC                 & 5.8/8 & 21.3/8$^\dagger$ & 7.4/7 & 17.6/16 \\
               & w/ SRC                  & 5.5/8 & 18.4/8$^\dagger$ & 6.3/7 & 13.3/16 \\
               & w/ b-b SRC              & 5.5/8 & 18.1/8$^\dagger$ & 6.1/7 & 17.7/16 \\
\hline
\textsc{NEUT}  & w/o SRC                 & 3.5/8 & 5.2/8  & 7.3/7 & 23.9/16 \\
               & w/ SRC                  & 3.5/8 & 5.6/8  & 7.3/7 & 32.5/16$^\dagger$ \\
               & w/ b-b SRC              & 2.8/8 & 4.8/8  & 8.8/7 & 20.7/16 \\
               & w/ b-b SRC box & 2.7/8 & 4.2/8  & 9.0/7 & 22.8/16 \\
               & w/ b-b SRC iso. & 3.5/8 & 5.3/8  & 7.5/7 & 23.7/16 \\
\end{tabular}
\end{ruledtabular}
\end{table*}

The predictions show this pattern in both generators. The realistic partner moves CORR strength from the
tail into the threshold bin, $26.2\le E_m<31.2$~MeV. The b-b partner leaves this bin nearly unchanged and moves the strength below the threshold instead, mostly into the $1p_{3/2}$ peak bins, where its effect is small, and into the region below 11.2~MeV. The same CORR events therefore appear at, above, or below the threshold depending
only on the partner kinematics, which makes the threshold bin the most sensitive to them.

The $\chi^2$ values respond to the realistic partner in opposite directions: it lowers $\chi^2$ from
17.6 to 13.3 for \textsc{NuWro} and raises it from 23.9 to 32.5 for \textsc{NEUT}, while the b-b partner
leaves \textsc{NuWro} unchanged and lowers \textsc{NEUT} to 20.7. The change from the realistic
partner comes almost entirely from the threshold bin. The b-b improvement in
\textsc{NEUT} comes from
strength moved from the tail, which \textsc{NEUT} overestimates, to below the threshold. The two legacy \textsc{NEUT} prescriptions leave the threshold bin unchanged and give
$\chi^2$ values close to the prediction without SRC.

\section{Conclusion}
\label{sec:conclusion}

In this work, the SFs for $^{12}$C, $^{16}$O and $^{40}$Ar were constructed with the MF and CORR contributions treated and stored separately. The MF component is derived from RMF single-particle wavefunctions, while the CORR component incorporates explicit two-body dynamics. The CORR nucleon is sampled conditionally from the CORR model given the primary nucleon's kinematics, removing the strict back-to-back approximation that has been in place in \textsc{NEUT} and \textsc{NuWro} (with the exception of $^{40}$Ar in \textsc{NuWro}). Furthermore, the MF component is resolved into individual nuclear shells, allowing studies of shell-specific contributions to electron- and neutrino-nucleus interactions.

The implementations in \textsc{NEUT} and \textsc{NuWro} were validated and cross-checked against one another. Compared to the SFs previously used in these generators, the new SFs predict slightly larger CCQE cross sections, primarily due to their smaller CORR contributions. The new SFs also provide a description of inclusive $(e,e')$ scattering data comparable to that of the existing SFs.

To investigate the impact of realistic SRC partner modeling on exclusive final states, predictions were compared with the CC$1\mu2p0\pi$ cross-section measurement from the MicroBooNE experiment. We found that the differences between the generators, arising from modelling differences of non-QE interactions and FSI, were larger than those due to the SRC modeling itself. Realistic partner sampling increases the selected cross section by 7\% in \textsc{NuWro} and 2\% in \textsc{NEUT}, improving the $\chi^2$ values for all three measured distributions from \textsc{NuWro} while leaving them largely unchanged for \textsc{NEUT}. Overall, \textsc{NuWro} underestimates the
$\cos\theta_{\mu,P_{\rm sum}}$ distribution for all prescriptions, whereas \textsc{NEUT} is
consistent with the data in all three distributions.

The SFs were then benchmarked against the missing-energy distribution measured by the JSNS$^{2}$ experiment using monoenergetic neutrinos from kaon decay at rest. Both generators broadly reproduce the $^{12}$C shell structure, but predict different strengths in the bins around the $1p_{3/2}$ shell. Realistic partner sampling concentrates the CORR events in the bin containing the two-nucleon threshold, whereas b-b sampling, which reproduces the partner energy only on average, spreads these events around the threshold and places a large fraction in the kinematically forbidden region below it. This behavior is observed in both generators.

The MicroBooNE and JSNS$^{2}$ measurements probe
complementary aspects of the partner kinematics: the CM motion of the pair through $\delta P_T$ and the
energy balance through $E_m$. Realistic partner sampling treats both consistently, whereas the b-b partner sampling
neglects the CM motion and conserves energy only on average. The comparisons also demonstrate that the sensitivity to SRC modeling depends on the observable. In MicroBooNE, the effects of SRC modeling are difficult to disentangle from differences in non-QE and FSI modeling. 
In contrast, the JSNS$^{2}$ missing-energy measurement provides a more direct test of the partner modeling and shows consistent differences between the sampling prescriptions in both generators.

To our knowledge, this work represents the first simultaneous development of a nuclear model in
two neutrino MC event generators, \textsc{NuWro} and \textsc{NEUT}. Beyond the particular SFs constructed here, the main contribution is the framework itself: a separated SF with shell-resolved MF and CORR components, and a CORR partner sampled conditionally on the momentum and removal energy of the struck nucleon. The
framework is independent of how the MF component is obtained, allowing better-constrained MF SFs to be combined with the same partner-sampling prescription. Furthermore, the shell-resolved MF grids provide a foundation for shell-dependent initialization of intranuclear cascade models. A natural extension is to incorporate correlations between the initial nucleon's position and momentum through the Wigner distribution of each shell~\cite{Banerjee:2026gpi}. These developments provide a path towards more consistent descriptions of nuclear structure and FSI within neutrino event generators. Studies of the impact of shell-based sampling on the cascade are underway. 

\section*{Acknowledgments}

R.D.B. is grateful to Jan T. Sobczyk for fruitful discussions during the scope of this work. R.D.B. is supported by the National Science Center under grant UMO-2021/41/B/ST2/02778. J.~McKean was supported by Grant-in-Aid for JSPS Research Fellows, JSPS KAKENHI Grant No. 25KF0223.

\makeatletter
\@addtoreset{figure}{section}
\@addtoreset{table}{section}
\makeatother

\renewcommand{\thefigure}{\Alph{section}\arabic{figure}}
\renewcommand{\thetable}{\Alph{section}\arabic{table}}

\appendix

\section{Formulae for target-dependent parameters}
\label{app:convolution}

For each Gaussian component of $n_{\rm rel}$, the convolution in Eq.~\eqref{eq:onebody_from_rel} gives
\begin{equation}
b_i=\frac{4\alpha_{\rm cm}\alpha_i}{4\alpha_{\rm cm}+\alpha_i},
\quad
a_i=C_A\,A_i\left(\frac{4\alpha_{\rm cm}}{4\alpha_{\rm cm}+\alpha_i}\right)^{3/2}.
\end{equation}
The parameters of $n_{\rm rel}$ can be obtained directly as
\begin{equation}
\alpha_i=\frac{4\alpha_{\rm cm}b_i}{4\alpha_{\rm cm}-b_i},\quad
A_i=\frac{a_i}{C_A}\left(\frac{4\alpha_{\rm cm}}{4\alpha_{\rm cm}-b_i}\right)^{3/2}.
\label{eq:Ai}
\end{equation}

The parameters $C_A$, $\alpha_{\mathrm{cm}}$, $a_i$, and $b_i$ are taken from
Ref.~\cite{CiofidegliAtti:1995qe}, with the $^{40}$Ca parametrization used for $^{40}$Ar. The corresponding values of $A_i$ and $\alpha_i$ are then obtained from Eq.~\eqref{eq:Ai}. \(E^{(2)}_{\rm thr}\) is determined as,
\begin{equation}
E_{\mathrm{thr}}^{(2)}
=
B(A,Z)-B(A-2,Z-1),
\label{eq:two_nucleon_threshold}
\end{equation}

for a CORR \(pn\) pair, where $B(A,Z)$ is the binding energy of the initial nucleus with mass number $A$ and proton number $Z$~\cite{Wang:2021xhn}.

\section{Cross-section comparison}
\label{app:tot-xsec}

\begin{figure*}[!tp]
\centering
    \includegraphics[width=0.9\textwidth]{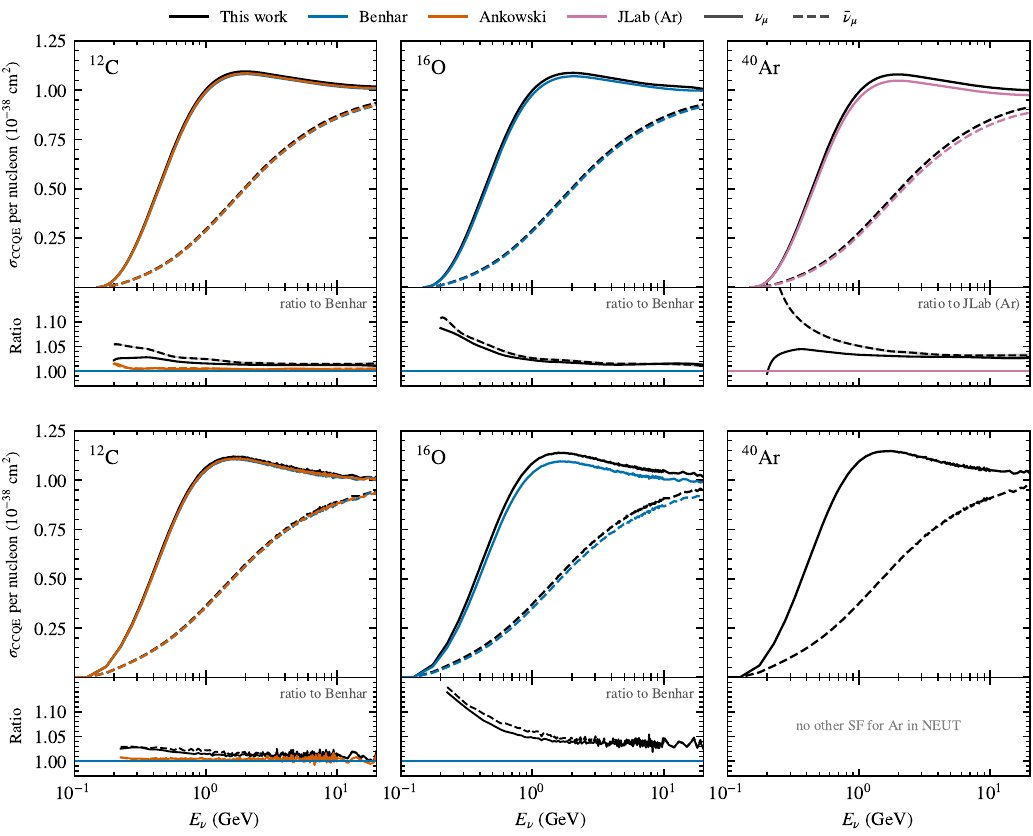}
    \caption{\textsc{NuWro} (top) and \textsc{NEUT} (bottom) CCQE
    cross sections per active nucleon for $\nu_\mu$ (solid) and
    $\bar\nu_\mu$ (dashed) on $^{12}$C, $^{16}$O, and $^{40}$Ar,
    obtained with the SFs of this work and SFs of Refs.~\cite{PhysRevD.72.053005,PhysRevC.110.054612, PhysRevD.105.112002,JeffersonLabHallA:2022ljj}.
    Lower panels: ratios to the Benhar ($^{12}$C, $^{16}$O)
    and JLab ($^{40}$Ar) results. Bands show statistical
    uncertainties. Note that there is no other SF implementation
    for $^{40}$Ar in \textsc{NEUT}.}
    \label{fig:B1}
    \vspace{0.4cm}
\includegraphics[page=1,width=0.9\textwidth]{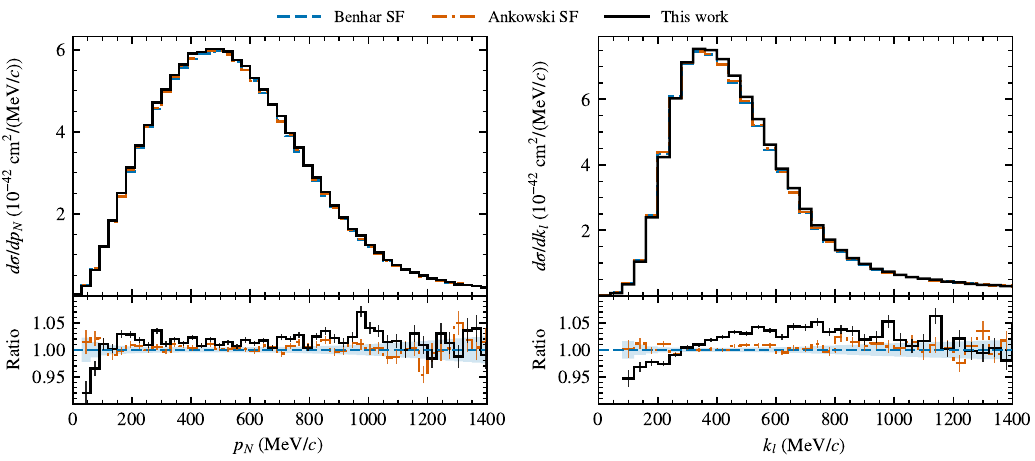}
    \caption{Flux-averaged $\nu_\mu$ CCQE distributions on $^{12}$C
    for the T2K ND280 flux, obtained in \textsc{NEUT} with the SFs
    of Benhar \textit{et al.}~\cite{SF:BENHAR1994493}, Ankowski \textit{et al.}~\cite{PhysRevC.110.054612}, and
    this work: momentum of the struck nucleon at the primary
    vertex, $p_N$ (left), and muon momentum, $k_l$ (right).
    The lower panels show the ratios to the results obtained
    with the SF of Benhar \textit{et al.}; the error bars
    indicate the statistical uncertainties.}
    \label{fig:NEUT_SF_kinematic_comp}
\end{figure*}

Figure~\ref{fig:B1} shows the total CCQE cross section using the SFs of this work, with the SFs previously available, both for \textsc{NuWro} and \textsc{NEUT} as a function of neutrino energy. As explained in Sec.~\ref{subsec:comp_sf}, the SFs of this work produce slightly higher cross-section than the other SFs. Figure~\ref{fig:NEUT_SF_kinematic_comp} presents flux-averaged observables for \(\nu_\mu\) CCQE scattering on $^{12}$C with the T2K ND280 flux in \textsc{NEUT}.

\section{Channel breakdown}
\label{app:channel-breakdown}
\begin{figure*}[!tp]
\centering
    \includegraphics[width=0.9\textwidth]{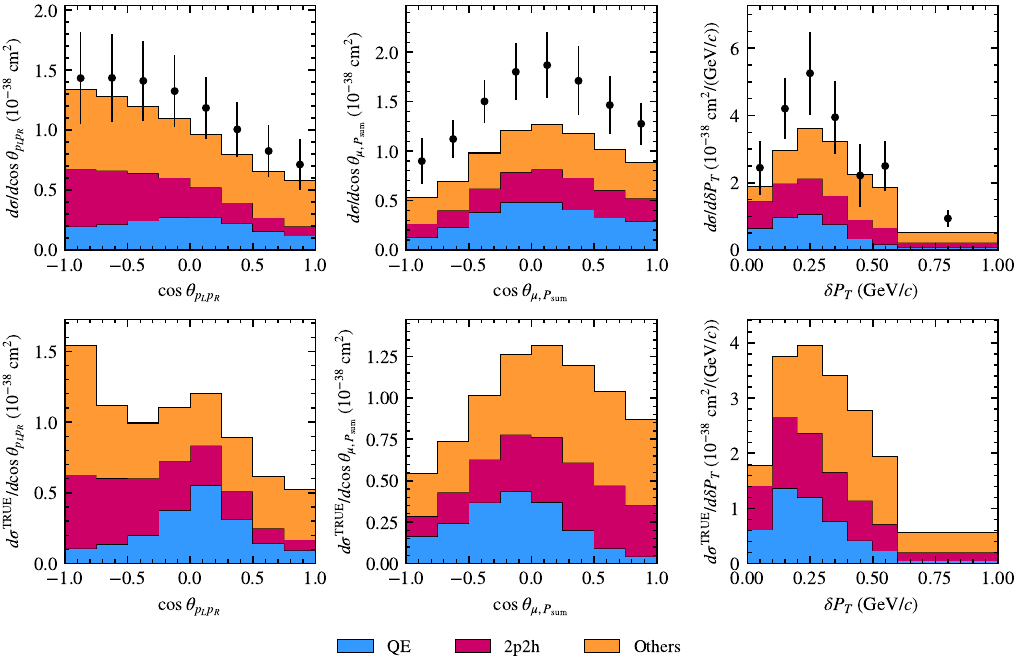}
    \caption{Channel breakdown of the \textsc{NuWro} prediction with the SF and SRC model of this work for the MicroBooNE CC1$\mu$2p0$\pi$ measurement on $^{40}$Ar.
    Left to right: $\cos\theta_{{p}_L{p}_R}$,
    $\cos\theta_{\mu,{P}_{\rm sum}}$ and $\delta P_T$. The stacked histograms show the QE, 2p2h and other contributions. Top row: prediction regularized with $A_C$, compared with the MicroBooNE data. $A_C$ is applied to each channel separately. Bottom row: the true prediction before applying \(A_C\).}
    \label{fig:cc2p_breakdown_nuwro}
    \vspace{0.4cm}
    \includegraphics[width=0.9\textwidth]{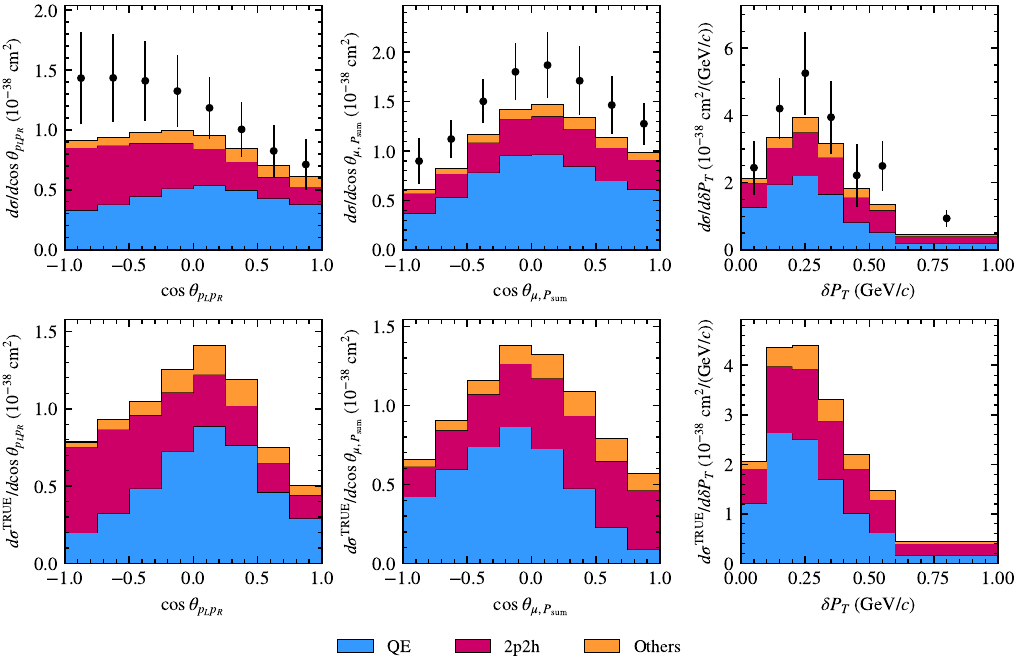}
    \caption{Same as Fig.~\ref{fig:cc2p_breakdown_nuwro}, but for \textsc{NEUT} prediction.}
    \label{fig:cc2p_breakdown_neut}
\end{figure*}

Figures~\ref{fig:cc2p_breakdown_nuwro} and \ref{fig:cc2p_breakdown_neut} show the comparison to MicroBooNE data shown in Fig.~\ref{fig:cc2p} broken down by channel for \textsc{NuWro} and \textsc{NEUT} respectively, both in the true and regularized space. For \textsc{NuWro}, the ``Others'' channel (i.e. non-QE and non-MEC) is the most abundant channel for the majority of the bins across all three variables. In \textsc{NEUT}, however, the QE and 2p2h channels form the vast majority of the signal strength. 

\section{Short-range correlation legacy criteria}
\label{app:legacy}

For $^{40}$Ar, \textsc{NuWro} already has an option available to sample the CORR nucleon from the CORR part of the SF, see Ref.~\cite{Ankowski:2025umq}. For $^{12}$C and $^{16}$O, before this work, neither generator sampled the partner from a CORR SF. A QE event was tagged as an SRC event by phenomenological criteria on the momentum $p$ and removal energy $E$ of the struck nucleon, and a partner was then ejected back-to-back to the initial struck nucleon, $\mathbf{h}=-\mathbf{p}$. For \textsc{NuWro}, this was done with the CORR partner being the opposite isospin to the initial struck nucleon. In \textsc{NEUT}, however, it has a 95\% chance of being the opposite isospin. In \textsc{NuWro}, an event is tagged as an SRC event if two
conditions hold:

\begin{enumerate}
    \item[(i)] $(p,E)$ lies in the CORR region of the $(p,E)$ plane, bounded by a phenomenological,
nucleus-dependent curve.
\item[(ii)] The energy transfer exceeds the kinetic energies of the two outgoing nucleons by more than
14~MeV.
\end{enumerate}

In \textsc{NEUT}, the default criterion is a box cut: an event is tagged as an SRC event if $p>300$~MeV/$c$ or $E>100$~MeV, with no energy transfer condition (``w/ b-b SRC box''). \textsc{NEUT} also adapted the phenomenological cuts from \textsc{NuWro} but changed the energy transfer condition to be the two-nucleon knockout threshold for the given isospin pairing (``w/ b-b SRC iso.''). 

\FloatBarrier
\bibliography{main}
 
\end{document}